\documentclass[utf8]{FrontiersinHarvard} 

\usepackage{url,hyperref,lineno,microtype,subcaption}
\usepackage[onehalfspacing]{setspace}
\usepackage{xcolor}
\usepackage{xurl}
\usepackage{array}
\newcolumntype{L}[1]{>{\raggedright\arraybackslash}p{#1}}

\def\keyFont{\fontsize{8}{11}\helveticabold }
\def\firstAuthorLast{S. Orlando {et~al.}} 
\def\Authors{Salvatore Orlando\,$^{1,*}$, Simona Ottaviano\,$^{2}$}
\def\Address{$^{1}$INAF -- Osservatorio Astronomico di Palermo, Palermo, Italy\\
$^{2}$Istituto per le Tecnologie Didattiche (ITD), Consiglio Nazionale delle Ricerche (CNR), Palermo, Italy
}
\def\corrAuthor{Salvatore Orlando}

\def\corrEmail{salvatore.orlando@inaf.it}

\begin{document}
\onecolumn
\firstpage{1}

\title[Immersive Visualization and Virtual Reality in Astrophysics]{Immersive Visualization and Virtual Reality in Astrophysics: New Approaches to Scientific Exploration and Communication} 

\author[\firstAuthorLast ]{\Authors} 
\address{} 
\correspondance{} 

\extraAuth{}

\maketitle


\begin{abstract}
Advances in numerical simulations of astrophysical phenomena are generating increasingly complex and multidimensional datasets, making visualization a fundamental component of modern astrophysical research. Beyond its traditional communicative role, scientific imaging is increasingly recognized as a tool for scientific understanding, supporting the exploration, interpretation, and analysis of astrophysical phenomena. In this context, immersive technologies such as Virtual Reality (VR) provide new ways to interact with simulations, enabling more intuitive analyses of spatial structures, dynamical processes, and multi-wavelength information.
This paper examines how immersive visualization can complement established methods for analyzing and communicating astrophysical data, drawing on the experience of the 3DMAP-VR project. Through examples ranging from interactive 3D models to proof-of-concept tools for volumetric rendering and VR-triggered data interrogation, we discuss the opportunities and limitations of immersive approaches. These examples demonstrate the technical feasibility of integrating VR into astrophysical workflows and illustrate its potential for exploring complex spatial structures. However, the extent to which immersion improves scientific performance over conventional desktop visualization remains an open question that requires controlled, task-specific evaluation. We also discuss how simulation-based representations can be adapted for education and public engagement while preserving transparency about their scientific origin and fidelity.

\tiny
 \keyFont{ \section{Keywords:} astronomy, visualization, scientific imaging, astrophysics, multi-wavelength data, numerical simulations, immersive technologies (VR/XR), science communication/education} 
\end{abstract}

\section{Introduction}

Numerical simulations have been part of astrophysics since the early days of electronic computing, when the first hydrodynamic models of stellar explosions were developed (e.g., \citealt{Colgate1966}). Over the past two decades, the growth of computing power has made multi-dimensional simulations one of the main pillars of modern astrophysics. Multi-dimensional (magneto)-hydrodynamic (HD/MHD) models are now routinely used to investigate phenomena ranging from accretion onto young stellar objects and protostellar jets to nova outbursts and the evolution of supernova remnants (e.g., \citealt{2011MNRAS.415.3380O, 2019A&A...624A..50C, 2017MNRAS.464.5003O, uog21, 2025A&A...696A.108O}; for protostellar jets, \citealt{2016A&A...596A..99U}). These models are produced by sophisticated parallel codes (e.g., \citealt{for00, 2012ApJS..198....7M}) running on high-performance computing (HPC) facilities, where a single three-dimensional (3D) simulation may require tens of thousands of CPU cores, and increasingly GPU accelerators, and millions of computing hours. The outcome is a wealth of multidimensional, time-dependent data cubes, each describing the evolution of several physical quantities (density, temperature, velocity, magnetic field, chemical composition, synthetic emission) over a wide range of spatial and temporal scales.

As numerical models grow in accuracy and complexity, the bottleneck of the scientific workflow is shifting from the production of the data to their interpretation. Extracting physical insight from a modern 3D simulation is a challenge in itself: the structures of interest are often intertwined, intrinsically 3D, and evolve in time. In this context, visualization is no longer a final, cosmetic step. It acts as an interpreter, a formal transformation process that bridges the gap between raw data and meaningful comprehension, turning complexity into clarity (\citealt{Padilla2018}). Scientific imaging is thus increasingly recognized as a tool for discovery that supports the exploration, interpretation, and analysis of astrophysical phenomena, in addition to its traditional role of communicating results.

Standard visualization and analysis tools, however, mostly rely on two-dimensional (2D) representations displayed on flat screens. Such representations struggle to convey the spatial relationships among the components of a complex 3D system, and make it hard to identify and follow specific features as they evolve. Immersive technologies, and Virtual/Augmented Reality (VR/AR) in particular, offer a complementary approach. By placing the researcher inside the model, VR allows natural navigation, direct manipulation, and intuitive inspection of spatial structures and dynamical processes. Over the last decade VR has been widely adopted for education and public outreach, but its routine use for scientific analysis is still in its infancy, and ad-hoc techniques and methodologies must be developed (e.g., \citealt{2023MmSAI..94a..13O}).

In this paper we discuss the role of immersive visualization in contemporary astrophysics, drawing on the experience of the 3DMAP-VR project (3-Dimensional Modeling of Astrophysical Phenomena in Virtual Reality; \citealt{2019RNAAS...3..176O}). The project follows a three-phase workflow: (i) produce, from physical models to high-resolution numerical simulations; (ii) explore, from simulations to physical understanding through the analysis of the datasets; and (iii) explain/communicate, from scientific visualization to scientific storytelling. The same models, suitably processed, can serve different purposes through different kinds of representation: scientific visualizations for research, schematic sketches for teaching, and artistic impressions for engaging broad audiences. This allows a single computational effort to generate scientific insight, educational resources, and public engagement (see, e.g., the 3D-printed models for visually impaired audiences; \citealt{2019JCOM...18..201A, 2020FrEaS...8..541A}).

The central question addressed here is not whether VR should replace conventional scientific visualization, but how immersive interaction can be integrated into an astrophysical workflow and which tasks may benefit from it. We distinguish three related but different objectives: (i) enabling the inspection of complex 3D structures; (ii) supporting the interrogation and interpretation of simulation data; and (iii) communicating astrophysical models to students and the public. These objectives place different demands on data fidelity, interaction, quantitative accuracy, and usability. The examples presented below illustrate how these requirements can be addressed in practice, while also identifying the aspects that still require systematic evaluation. The applications discussed below, including the StarBlast VR application (Sect.~\ref{sec3}), are presented as examples of these objectives; this paper is a perspective on the role of immersive visualization in the astrophysical workflow, rather than a technical report on a single application.

The paper is organized as follows. Section \ref{sec2} discusses scientific data analysis and visualization, with a focus on the principles of effective visualization design. Section \ref{sec3} introduces immersive environments and VR-based tools for exploring and analyzing simulation data. Section \ref{sec4} presents applications in research, education, and public outreach, highlighting the interdisciplinary nature of modern astrophysical imaging, at the intersection of computational modeling, visualization science, human perception, and scientific communication. Finally, Section \ref{sec5} summarizes the main findings and presents our conclusions.

\section{From Data to Understanding: Analysis and Visualization of Astrophysical Simulations}
\label{sec2}

\subsection{The visualization pipeline}

The output of modern HD/MHD simulations is not directly interpretable. A single simulation run may produce hundreds of snapshots, each containing multiple 3D physical variables, such as mass density, temperature, velocity, magnetic field, and chemical composition, distributed across computational grids that may comprise billions of cells. Transforming these vast numerical datasets into physical understanding therefore requires a carefully designed sequence of processing and visualization steps.

This challenge reflects a fundamental aspect of human cognition: although numerical simulations produce numbers, human beings have evolved to perceive, interpret, and interact with a 3D world. Our everyday experience relies on recognizing objects, understanding spatial relationships, and anticipating the physical consequences of motion. These perceptual and cognitive abilities have been essential to survival throughout human evolution, enabling our ancestors to detect and evade predators, pursue prey, and navigate complex environments. They continue to underpin our ability to interpret spatial configurations and make sense of the world around us. Exploiting these abilities in scientific computing requires an interpretative bridge between abstract numerical data and representations that are accessible to human perception and reasoning.

Scientific visualization provides this bridge through a sequence of interconnected transformations. The process begins with data reduction, in which raw simulation variables are combined to derive physically meaningful quantities, such as the density of a specific plasma component, the Mach number, or a complex configuration of the magnetic field. Where possible, these quantities are further used to construct synthetic observables, such as X-ray or radio emission, enabling direct comparisons between numerical predictions and astronomical observations. The resulting data are then mapped onto visual primitives (including surfaces, volumes, lines, glyphs, colors, and opacities) and rendered as images or animations that reveal the spatial structures and physical processes encoded in the simulations.

\begin{figure}[t!]
\begin{center}
\includegraphics[width=17cm]{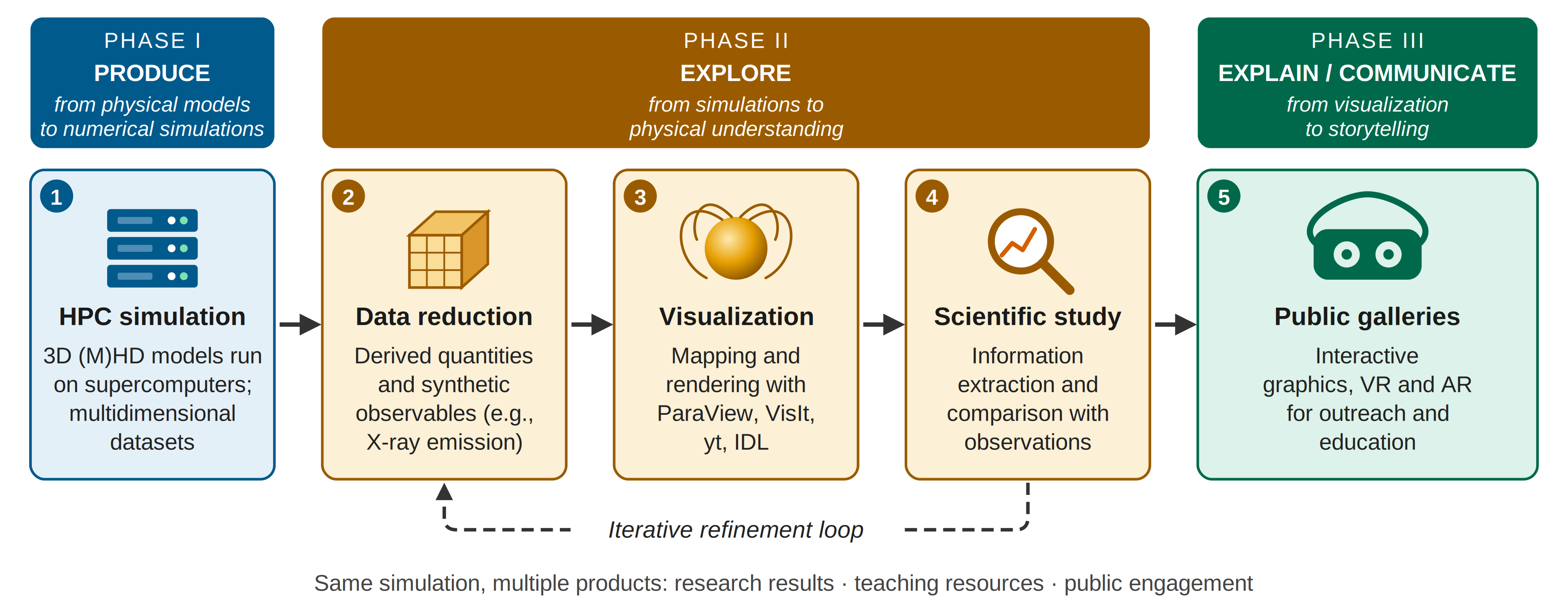}
\end{center}
\caption{From simulation to audience in 3DMAP-VR: the scientific visualization pipeline. The workflow encompasses high-performance computing, data reduction and the generation of synthetic observables, visual mapping and rendering using tools such as ParaView, VisIt, yt, and IDL, scientific analysis and information extraction, and the communication of results through public galleries of interactive visualizations, VR, and AR. The pipeline is organized into three overarching phases: Produce, Explore, and Explain/Communicate.}\label{fig:1}
\end{figure}

The final stage involves the researcher, who interprets these visual representations to identify relevant structures, explore physical relationships, and develop an understanding of the underlying phenomena. This interaction is not merely the endpoint of a linear workflow; rather, it closes an iterative feedback loop. The structures and patterns revealed through visualization guide the selection of new quantities, the refinement of data reduction procedures, and the design of subsequent visual representations. In this way, scientific visualization becomes more than a means of displaying simulation results: it is an integral component of the scientific investigation, helping researchers transform numerical data into physical insight by combining computational analysis with human perceptual and cognitive capabilities. The same iterative relation between reading and constructing visualizations is central to current frameworks of data visualization literacy (\citealt{Borner2019}). Our workflow, developed within the 3DMAP-VR project, mirrors this logic in three phases (Fig.~\ref{fig:1}): Produce (physical model, numerical setup, HPC simulation), Explore (analysis of the datasets, identification of structures and processes, connection with theory and observations), and Explain/Communicate (translation of the results into representations suited to different audiences).

\subsection{Techniques and tools for 3D data}

The astrophysical community relies on a well-established toolbox to analyze volumetric data (see \citealt{2008NJPh...10l5008K, 2011PASA...28..150H, 2025A&C....5000896F} for reviews, and \citealt{2013MNRAS.429.2442H, 2026A&C....5501068T} for implementations on GPUs and HPC systems). 2D slices and projections are the workhorse of quantitative analysis, as they preserve the numerical values and are straightforward to compare across models. Isosurfaces extract the boundary of a region at a given value of a scalar field (e.g., the contact surface of an ejecta distribution), volume rendering displays the field as a semi-transparent medium by integrating emission and absorption along the line of sight, streamlines and field lines trace vector fields such as the magnetic field, and glyphs (arrows, cones) encode direction and magnitude at discrete points. In practice these techniques are combined: for example, we usually adopt a mixed technique of multilayer isodensity surfaces with different opacities, so that inner and outer structures remain simultaneously visible. These operations are implemented in general-purpose, open-source platforms such as ParaView\footnote{\url{https://www.paraview.org}}, VisIt\footnote{\url{https://visit-dav.github.io/visit-website}}, and yt\footnote{\url{https://yt-project.org}}, as well as in scripting environments such as IDL or Python.

\begin{figure}[t!]
\begin{center}
\includegraphics[width=17.5cm]{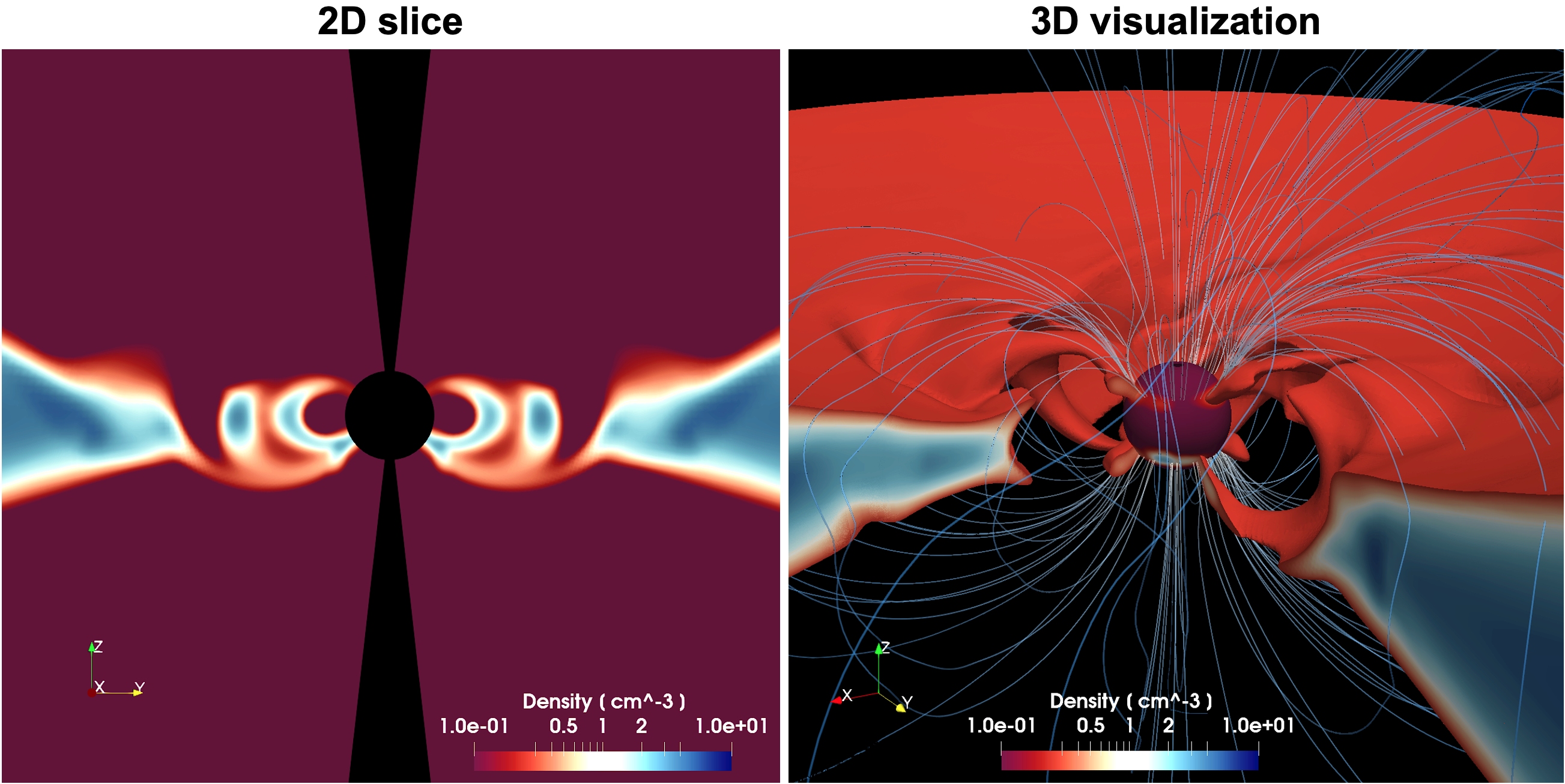}
\end{center}
\caption{Traditional 2D vs 3D visualization on screen of the same model. Left: 2D slices (particle number density) of the T Tauri accretion model of \cite{2011MNRAS.415.3380O, 2019A&A...624A..50C}. Right: 3D rendering of the same snapshot combining the disk surface and magnetic field lines (ParaView). The two views are complementary: slices provide quantitative information, while the 3D view reveals the global geometry, including that of the magnetic field. An interactive 3D version of the same model, which can be explored in a web browser or in a VR headset, is available at \url{https://skfb.ly/6RPnX}.}\label{fig:2}
\end{figure}

Fig.~\ref{fig:2} illustrates both the potential and the limitations of this approach, using our 3D MHD model of mass accretion onto a classical T Tauri star (\citealt{2011MNRAS.415.3380O, 2019A&A...624A..50C}). A conventional scripted analysis produces 2D maps of the density and temperature in a plane containing the stellar rotation axis. These are indispensable for quantitative work, but they sample only a tiny fraction of the computational domain. A 3D rendering that combines the surface of the accretion disk, the magnetic field lines, and the accretion funnels immediately reveals the geometry of the system, namely the interplay between the stellar dipole and the disk and the non-axisymmetric character of the flow, which is hard to infer from any individual slice. Even the 3D view, however, is a projection onto the screen: depth is conveyed only by cues such as occlusion, perspective, and motion, and complex configurations remain ambiguous. This is the main limitation that motivates the use of immersive environments, discussed in Sect.~\ref{sec3}.

Adding a third dimension is not neutral with respect to the data. On a flat screen, perspective makes the apparent size of a structure depend on its distance from the camera, occlusion hides parts of the domain, and a projection can make two distant structures appear connected. \citet{Tufte2001} warned that decorative or unnecessary dimensions distort the perception of quantities (the ``lie factor'' of a graphic), and the same risk applies to 3D renderings in which apparent sizes, colors, or brightness are read as quantitative information. For this reason, in our practice 3D views are used to understand geometry and topology, while quantitative statements are always checked on slices, profiles, or integrated quantities. The analysis of the strengths and limits of immersive environments for data analysis is the subject of the emerging field of immersive analytics (\citealt{Marriott2018, Dwyer2018}).

\subsection{Designing an effective visualization}
\label{sec2.3}

Producing an image from data is easy; producing an effective one is a design problem, and nature offers a useful model of how to solve it. The colors and shapes of a flower are not a useless luxury, but a strategy to attract the attention of pollinating insects. The more conspicuous the flower, the more likely an insect is to land on it, and when the insect flies away it carries pollen with it, so that the flower's genetic ``message" is dispersed. A scientific visualization works in the same way. It must first capture the attention of its audience, opening a communication channel through which information, in our case the results obtained with the model, can be transferred. This is the essence of dissemination in its literal sense, which derives from the Latin {\em disseminare}, ``to scatter seed": the dispersal of pollen by flowers, and of knowledge by scientific visualizations.

The analogy also carries a caveat. In most flowers the visual signal is paired with a reward, the nectar, which makes the encounter worthwhile for the insect. Likewise, attraction is only the first step of a visualization: the attention it gains must be repaid with real content, and an image that is striking but uninformative fails in the same way as one that is accurate but ignored. Beauty is therefore a means, not an end, and it must never come at the expense of the fidelity of the representation (see below).

\begin{figure}[t!]
\begin{center}
\includegraphics[width=17.5cm]{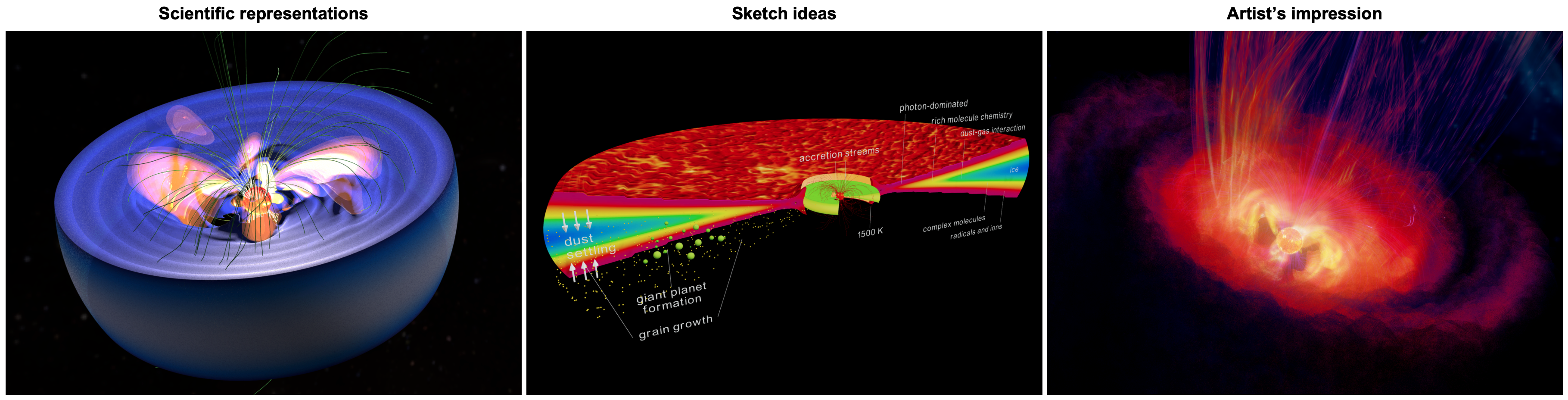}
\end{center}
\caption{The same physical system (accretion onto a young star; \citealt{2011MNRAS.415.3380O, 2019A&A...624A..50C}) in three representations: scientific (left panel), derived from the MHD simulation; sketch for education (center panel), showing the disk structure and the physical regimes; artist's impression (right panel) for public engagement. Each is designed for a different aim and audience. The models are  available on the Sketchfab platform at the following links: \url{https://skfb.ly/6RPnX}, \url{https://skfb.ly/6RKoB}, \url{https://skfb.ly/o6FDx}.}\label{fig:3}
\end{figure}

An effective visualization is the result of a sequence of design choices. These are made by asking what data are being shown (\citealt{Munzner2014}), why (which task the viewer is meant to perform, e.g., locating a structure, comparing two quantities, following an evolution), and how (which visual encoding and interaction best serve that task). In communication, a fourth question precedes the others: for whom is the image designed? The same simulation can legitimately be shown in very different ways depending on the answers. In our practice we distinguish three levels of representation, illustrated in Fig.~\ref{fig:3}:

\begin{itemize}

\item Scientific representation. Derived directly from the simulation data, with quantitative color scales, legends, and units. Its aim is to highlight specific features and structures and to discuss specific physical processes, for experts.

\item Sketch ideas (education). Schematic, simplified views that show the basic structure of an object or process (e.g., the layered structure of a protoplanetary disk and the different physical regimes it hosts). Their aim is to train students, so they trade quantitative detail for clarity.

\item Artist's impression. Visually rich renderings meant to attract interest (the ``wow effect") and to convey basic facts to a general audience, without claiming to reproduce the data at the pixel level.
\end{itemize}

The three levels are not hierarchical, and each of them is the right choice for a specific purpose. What matters is that the level of fidelity is declared. A visualization that mixes data-driven and imagined elements without saying so can mislead even when each element is individually plausible. For this reason, in our galleries (Sect.~\ref{sec4}) we label whether an asset is derived from a simulation, from a schematic model, or from an artistic interpretation.

Beyond the choice of representation, a number of design principles apply to every level, and to 2D figures as much as to 3D renderings: color, opacity, and annotation are routinely used to add further dimensions to a 2D plot. For each of them, two questions should be asked: how the choice affects what the viewer perceives, and how it affects the fidelity of the representation, i.e., how faithfully the visual encoding preserves the quantitative content of the data. A visual encoding that is perceptually misleading reduces fidelity even when the underlying data are rendered exactly.

\begin{figure}[t!]
\begin{center}
\includegraphics[width=17.5cm]{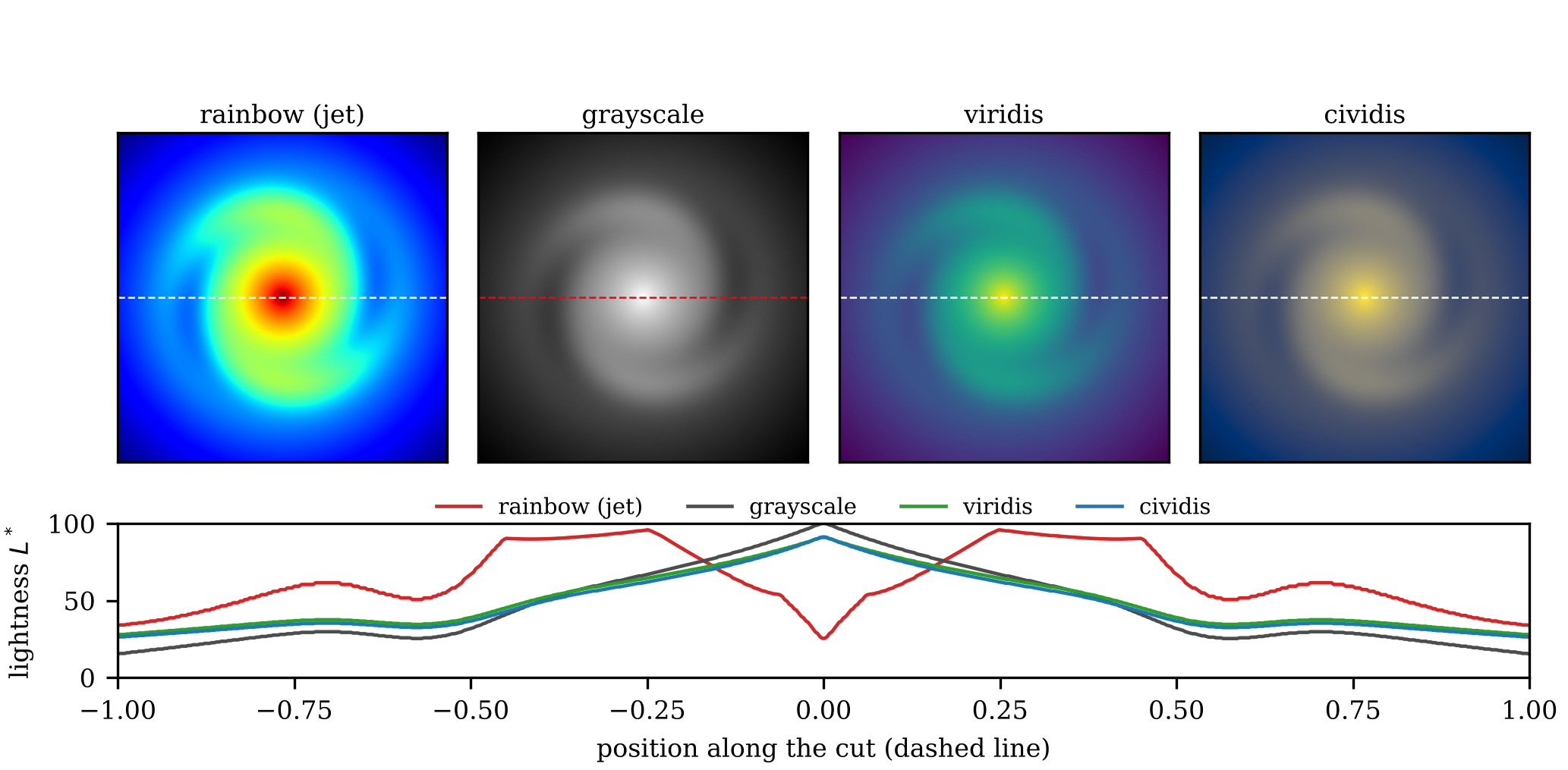}
\end{center}
\caption{Effect of the color map on the perception of a smooth field. Top: the same synthetic, smoothly varying field (without discontinuities) displayed with a rainbow (``jet''), a grayscale, and two perceptually uniform color maps (viridis and cividis). Bottom: perceived lightness ($L^*$ in the CIELAB color space) of each map along the cut marked by the dashed line. The non-monotonic lightness of the rainbow map produces apparent boundaries that are not present in the data and makes the maximum of the field appear darker than its surroundings.}\label{fig:cmaps}
\end{figure}

\begin{itemize}

\item \underline{Color}. This is one of the most powerful visual channels, but its effectiveness depends on how it is used. Rainbow color maps can introduce artificial boundaries and distort the perception of smooth gradients because their luminance varies non-monotonically. They may also be less accessible to readers with color-vision deficiencies. Perceptually uniform, color-blind-friendly maps are therefore generally recommended. However, some figures in this work retain rainbow or other non-uniform color maps inherited from legacy visualization software or selected for their visual impact. These choices represent a compromise between perceptual best practices and the practical and aesthetic considerations of scientific visualization. In astronomical imaging, where colors often encode physical quantities such as wavelength or temperature rather than natural appearance, the mapping should be chosen deliberately and clearly explained to the viewer (\citealt{Rector2007, Arcand2013}). Fig.~\ref{fig:cmaps} illustrates the effect on perception with a smooth synthetic field displayed with four color maps. With the rainbow (``jet'') map, the lightness of the colors varies non-monotonically along a cut through the field: the yellow and cyan bands are perceived as sharp boundaries, which could be mistaken for shocks or contact discontinuities, and the maximum of the field appears darker than its surroundings. A grayscale map is monotonic but offers a limited number of distinguishable levels, whereas perceptually uniform maps such as viridis or cividis combine a monotonic lightness with a wider range of hues and remain readable by people with color-vision deficiencies (\citealt{Borland2007, Nunez2018, Crameri2020}).

\item \underline{Opacity and occlusion}. In 3D, the principal trade-off is between showing the interior and preserving the context. Semi-transparent outer layers, cut-away views, and clipping planes allow inner structures to be seen without losing the spatial reference given by the outer envelope. Excessive transparency, however, produces cluttered images in which depth ordering is lost. In volume rendering, the transfer function that maps data values to opacity determines which structures are visible: it is a choice that should be reported together with the image, because a different transfer function can make the same structure disappear.

\item \underline{Lighting and shading}. Lighting has no counterpart in 2D plots, but it strongly affects the perception of 3D shapes. Isosurfaces are usually rendered with lit (shaded) materials, so that their curvature and orientation are perceived, whereas volume renderings are usually unlit, the color and opacity of each element being set directly by the data. Shading, highlights, and shadows help to read the shape of a surface, but they also modulate its apparent color, which then no longer maps exactly to the color bar. In our scientific renderings we therefore use a simple, fixed illumination of the scene, which does not move with the camera, so that the shading of a structure does not change while the model is rotated; in some models, additional spotlights are placed to highlight specific structures.

\item \underline{Visual hierarchy and annotation}. A good figure guides the eye. Contrast, brightness, and color saturation should be reserved for the feature that carries the message, while context elements remain subdued. Color bars, scale bars, time stamps, and labels are essential for scientific images and should be legible; in public-facing material, short captions and callouts that name the structures (e.g., ``torus", ``jet" for the Crab Nebula) replace the legend.

\item \underline{Time}. Most astrophysical phenomena are dynamical, and animations are often the most natural way to show them. Here the design choices include the time sampling, the use of a fixed or moving camera, and the visible time stamp. A camera that moves smoothly around the object can reveal its 3D structure through motion parallax, whereas an uncontrolled camera can disorient the viewer.
\end{itemize}

\subsection{From visualization to storytelling}

The last step of our workflow, Explain/Communicate, goes beyond the choice of representation. It aims to translate complex multidimensional data into visually engaging stories: sequences of images, animations, and interactive elements that lead the viewer from a question to an answer. A scientific narrative has the same ingredients as any narrative: a context (what is this system?), a development (what happens, and in which order?), and a resolution (what do we learn?). In a visualization, these correspond to the choice of the initial view, the temporal and spatial path through the data, and the final highlighting of the key result.

\begin{figure}[t!]
\begin{center}
\includegraphics[width=17.5cm]{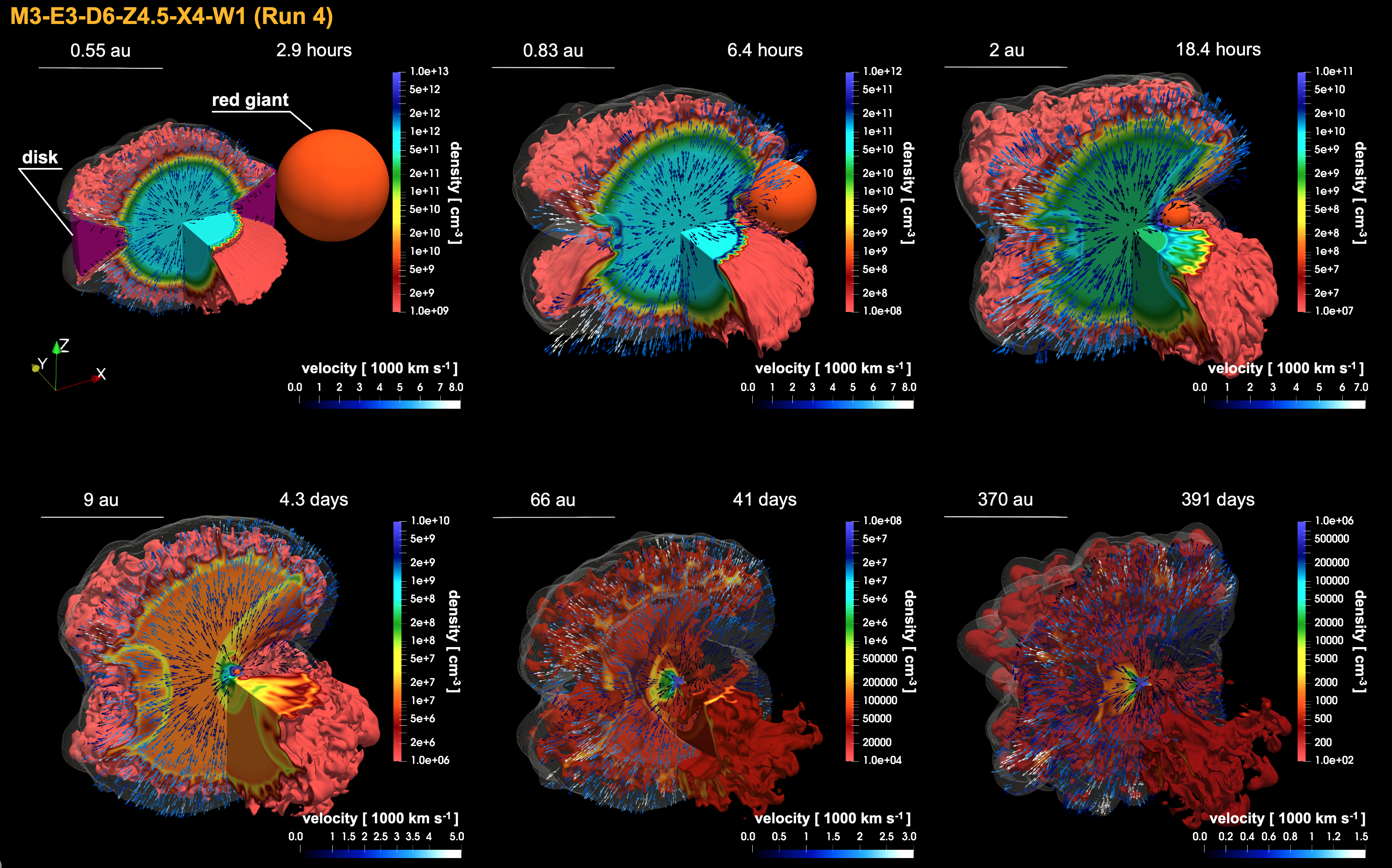}
\end{center}
\caption{Visual storytelling for a model of a nova blast wave (model M3-E3-D6-Z4.5-X4-W1; \citealt{2025A&A...704A.144O}). The sequence of panels shares the same viewpoint, and color conventions. A yardstick informing the reader of the change in length scale is shown in the upper left corner of each panel; it gives the length scale in the plane perpendicular to the line of sight that passes through the center of the white dwarf}. The ejecta (colored isosurface, color = gas density) are partially clipped to expose the internal structure (the density range is adjusted between panels to account for variations spanning several orders of magnitude and enhance the visibility of structures across the remnant); a semitransparent gray isosurface outlines the forward shock; blue arrows show the velocity field (color = flow speed); the RG companion (orange sphere) and the accretion disk (violet) are visible at early times only. Each panel is labelled with the time (upper right corner).\label{fig:4}
\end{figure}

Fig.~\ref{fig:4} shows how these ingredients can be built into a single figure. It displays the evolution of the blast wave in a 3D HD model of a nova outburst in a symbiotic system (T Coronae Borealis; \citealt{2025A&A...704A.144O}), in which a white dwarf (WD) accretes from a red giant (RG) companion. The figure is a sequence of panels, each rendering the same model at a different time, and its design follows three choices that serve the narrative.

\begin{enumerate}

\item A consistent visual grammar. Every component of the system has a fixed graphical encoding that does not change from panel to panel. The ejecta are a colored isosurface, with color mapped to gas density; the forward shock is a semitransparent gray isosurface; the velocity field is shown with blue arrow glyphs, whose color encodes the flow speed; and the compact or auxiliary components are given distinct hues, namely the RG companion as an orange sphere, and the accretion disk in violet. The viewpoint and color conventions are kept fixed throughout the sequence, allowing the viewer to learn this visual language from the first frame and interpret subsequent panels intuitively, without additional effort. As the blast wave expands rapidly, the spatial scale changes from panel to panel; a yardstick in the upper-left corner of each panel provides the corresponding length scale. Finally, each physical quantity is associated with its own color bar, ensuring that color remains quantitatively meaningful wherever required (Sect.~\ref{sec2.3}).

\item Layering and clipping. The principal difficulty in a 3D scene is the trade-off between interior and context. Here the ejecta isosurface is partially clipped, exposing the internal structure of the remnant, while the semitransparent shock surface preserves the outer envelope as a spatial reference. Without this layering, the figure would either hide the inner structure behind the outer shell or lose the sense of the overall extent of the remnant.

\item Time as the narrative axis. The panels are labelled with the time in the upper right corner, and different components appear and disappear along the sequence: the disk is visible only in the earliest frame, the RG companion is most conspicuous at early times. This acts as the context part of the story. It introduces the initial configuration of the system, and then lets the less relevant elements fade out as the blast wave expands. The viewer's attention is thus guided to the development, and finally to the resolution: the progressive collimation of the blast wave along the polar directions, which is the key result of the model and which is difficult to see in any single snapshot.

\end{enumerate}

Storytelling is not a way to ``dress up" results. When properly done, it helps experts too, because a well-built sequence often exposes relations between features that are missed when the data are inspected snapshot by snapshot, as in this case, where the shaping of the blast wave by the accretion disk emerges from the sequence as a whole. It also makes complex physical processes accessible to different audiences, namely experts, students, and lay audiences, which is central to the outreach applications discussed in Sect.~\ref{sec4}. The immersive technologies presented in the next section add a further dimension to this approach: instead of following a path chosen by the author, the viewer can become an active explorer of the model.

\section{Immersive Environments for Scientific Exploration}
\label{sec3}

\subsection{Why immersion?}

\begin{figure}[t!]
\begin{center}
\includegraphics[width=17.cm]{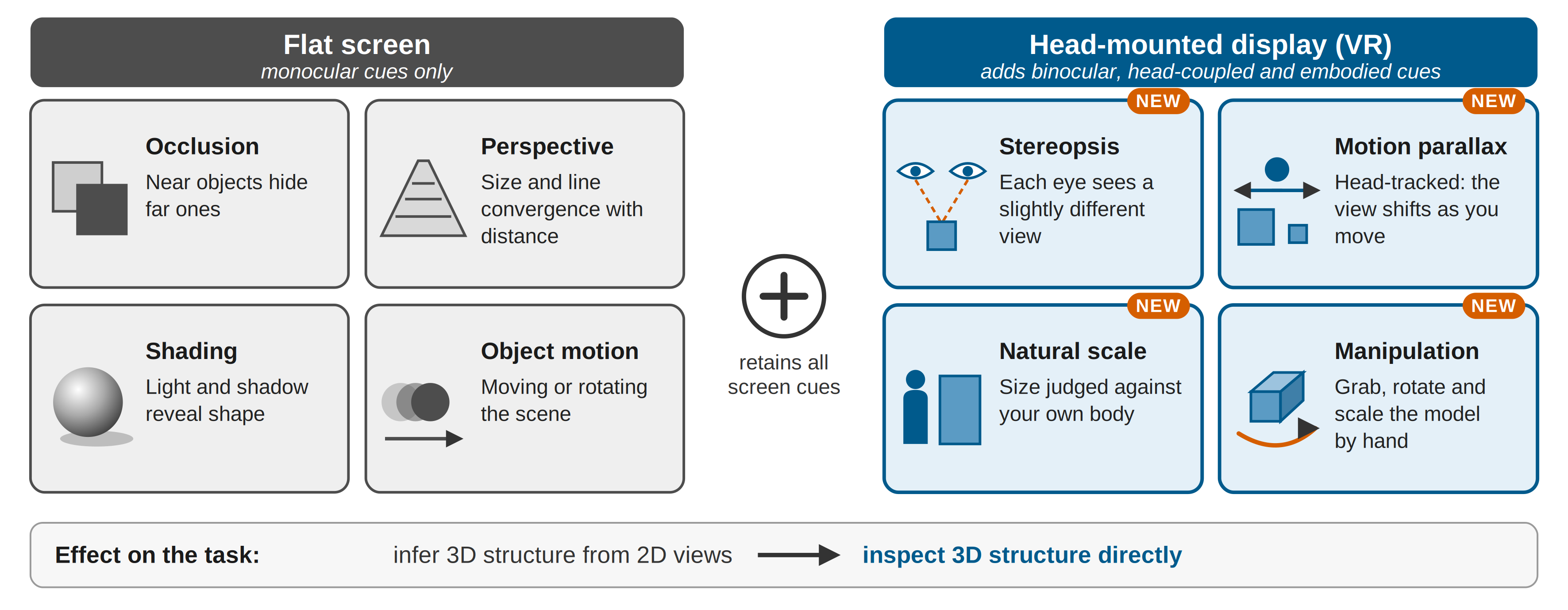}
\end{center}
\caption{Depth cues available on a flat screen and in a head-mounted display (HMD). A flat screen conveys depth through occlusion, perspective, shading, and object motion (left panel). An HMD retains all of these cues and adds stereopsis, head-tracked motion parallax, natural scale, and direct manipulation of the model (right panel, orange ``NEW" labels). Stereopsis and motion parallax are perceptual depth cues, whereas natural scale and direct manipulation are embodied cues that support the judgment of size and the interaction with the model. The combined effect is to change the task from inferring a 3D structure from a sequence of 2D views to inspecting it directly.}\label{fig5}
\end{figure}

The projection of a 3D scene onto a flat screen discards much of the information that the human visual system uses to perceive depth. Occlusion, perspective, and shading survive, but binocular disparity (stereopsis), motion parallax tied to the viewer's own head movements, and the sense of scale relative to one's own body are lost (see Fig.~\ref{fig5}). In an immersive environment these cues are restored: the model is perceived as an object occupying the space around the user, who can walk around it, look into it from any direction, and grasp it. For datasets in which the structures of interest are intertwined and intrinsically 3D, as in the ejecta of a supernova remnant, this is more than a cosmetic improvement. It changes the task from inferring a 3D geometry from a sequence of 2D views to directly inspecting it.

Immersive systems differ widely in cost, capability, and practicality (Table~\ref{tab:systems}). Projection-based environments such as CAVEs (\citealt{CruzNeira1993}) surround users with stereoscopic, head-tracked projections and allow small groups to share the same view, but they require a dedicated room, a cluster of projectors and computers, regular calibration and maintenance, and trained staff; their cost is typically orders of magnitude higher than that of a headset. Intermediate solutions exist. Stereoscopic projection or 3D displays viewed with passive or active glasses provide depth through binocular disparity, but without head tracking the perspective is correct only from one viewpoint and there is no motion parallax: when the viewer moves, the scene shears instead of revealing what lies behind a structure, so that part of the spatial information is lost or distorted. Head-tracked stereoscopic desktop displays restore motion parallax for one user in a limited volume, and light-field (``holographic'') displays provide a limited, glasses-free parallax to a few viewers at the same time.

Head-mounted displays (HMDs) have become the most practical option for the individual researcher. Standalone headsets such as the Meta Quest series include tracking, rendering hardware, and hand tracking in a portable, low-cost device, but their mobile graphics processors limit the size of the models (number of polygons, resolution of volume textures) that can be rendered at the required frame rate. The same headsets can be tethered to a workstation (PC VR), which provides the rendering power of a desktop graphics card at the price of a cable or a wireless link and a more complex setup. In both cases, high refresh rates and low latency are needed to reduce discomfort (\citealt{LaViola2000}). The combination of low cost, portability, and full head-tracked stereoscopy makes HMDs the natural choice for bringing immersive visualization to the individual researcher's workspace, to the classroom, and to outreach events, and they provide the technological basis for the approach described in this paper.

\begin{table}[t!]
\caption{Main classes of immersive and semi-immersive display systems. Costs are indicative orders of magnitude (hardware only, as of 2026) and vary widely with the configuration.}\label{tab:systems}
\centering
{\color{black}\small
\begin{tabular}{L{3.5cm}L{2.2cm}L{1.6cm}L{2.0cm}L{1.8cm}L{3.9cm}}
\hline
System & Indicative cost (EUR) & Stereo & Head-tracked parallax & Users & Notes \\
\hline
CAVE / multi-wall projection & $10^5$--$10^6$ & yes & yes (tracked user) & small group & dedicated room, maintenance, staff \\
Stereo projection or 3D screen with glasses (untracked) & $10^3$--$10^4$ & yes & no & group & correct perspective only from one viewpoint \\
Head-tracked stereo desktop display & $10^3$--$10^4$ & yes & yes, limited volume & 1 & desk-based, limited field of view \\
Light-field display & $10^2$--$10^4$ & glasses-free & limited & few & small volume, limited resolution \\
Standalone HMD & $10^2$--$10^3$ & yes & yes (6 DoF) & 1 (networked: several) & portable; mobile GPU limits model size \\
Tethered HMD (PC VR) & $10^3$ (+ workstation) & yes & yes (6 DoF) & 1 & desktop GPU; more complex setup \\
\hline
\end{tabular}}
\end{table}

Despite these advantages, immersive visualization has important limitations. Some users experience discomfort or cybersickness (\citealt{LaViola2000}), particularly when frame rates are low or artificial movements produce a mismatch between visual and vestibular cues. HMDs may also be less suitable for prolonged sessions and for tasks involving extensive reading, text entry, or numerical input. Furthermore, immersive interaction is typically designed around an individual user, unless dedicated collaborative capabilities are provided. Finally, although immersion can facilitate the qualitative exploration of complex spatial configurations, quantitative analysis still requires precise and reproducible tools for measuring physical quantities and interrogating the underlying data. VR should therefore be regarded as complementary to, rather than a replacement for, the conventional visualization and analysis methods discussed in Sect.~\ref{sec2}.

Whether immersion actually improves scientific analysis is an empirical question, and the available evidence remains mixed. Immersion is not a single, indivisible property, but results from a combination of display and interaction characteristics (including stereoscopic vision, head-tracked viewing, field of view, display fidelity, and interaction techniques) that can be varied independently. The contribution of each component depends on the task being performed (\citealt{Bowman2007}; see also \citealt{Dwyer2018, 2025A&C....5000896F} for a discussion of immersive displays). Consequently, the potential value of VR in astrophysics should be assessed for specific scientific tasks, such as identifying and tracing intertwined 3D structures or distinguishing genuine spatial connections from apparent overlaps in projection, rather than assumed to apply universally.

To clarify the scope of the evidence presented in this paper, we distinguish three levels of assessment. The first is technical feasibility: whether simulation data can be represented and manipulated within an immersive environment. The second is exploratory utility: whether immersive interaction provides useful opportunities to inspect spatial configurations, recognize structural relationships, and formulate physical interpretations. The third is scientific effectiveness: whether VR produces measurable improvements over conventional visualization, for example in accuracy, task-completion time, or agreement between independent users. The examples discussed here demonstrate technical feasibility and illustrate the potential exploratory utility of immersive approaches. However, establishing their scientific effectiveness requires controlled comparisons based on well-defined tasks, appropriate performance metrics, and representative astrophysical datasets. Such studies, particularly those using current hardware and realistic research workflows, remain limited (see Sect.~\ref{sec4.1}).

\subsection{From immersive visualization to interactive exploration}

In the 3DMAP-VR project (\citealt{2019RNAAS...3..176O}) we approached VR through a progression of increasing interactivity, driven by the goal of making simulations explorable without requiring the user to be a specialist in 3D graphics.

The first step was the creation of interactive 3D assets from the simulations. The outputs of the models are processed with the standard analysis tools (IDL, yt, ParaView, VisIt, MeshLab, MeshMixer) to produce meshes and textures of the different components, typically combining multilayer isodensity surfaces with different opacities. The resulting objects are uploaded to online platforms such as Sketchfab or Artstation (Table~\ref{tab:resources}), where they can be explored in a browser or in a headset, and where properties such as opacity, textures, and luminosity can be tuned. In practice, the workflow consists of the following steps: (i) the simulation output is read in ParaView or VisIt, where derived quantities are computed; (ii) one or more isosurfaces are extracted for each component of interest at selected thresholds, and the surfaces are colored by a physical quantity (e.g., density or temperature), the colors being stored as vertex colors or baked into textures; (iii) the meshes are exported in a standard format (e.g., PLY or OBJ) and cleaned, repaired, and decimated in MeshLab and MeshMixer, reducing the number of polygons while preserving the shape of the structures; (iv) the components are assembled, and opacity, materials, and lighting are set on the publishing platform. Decimation is essential for headsets: models with several million polygons can be explored on a desktop computer or a tethered headset, but they may be too heavy for standalone headsets. This approach, which does not require any specific hardware, allowed us to publish galleries of models from scientific simulations (accretion in young stellar objects, protostellar jets, nova outbursts, supernova remnants), as well as schematic and artistic models, and to reach a wide audience (see Sect.~\ref{sec4}).

\begin{figure}[t!]
\begin{center}
\includegraphics[width=17.5cm]{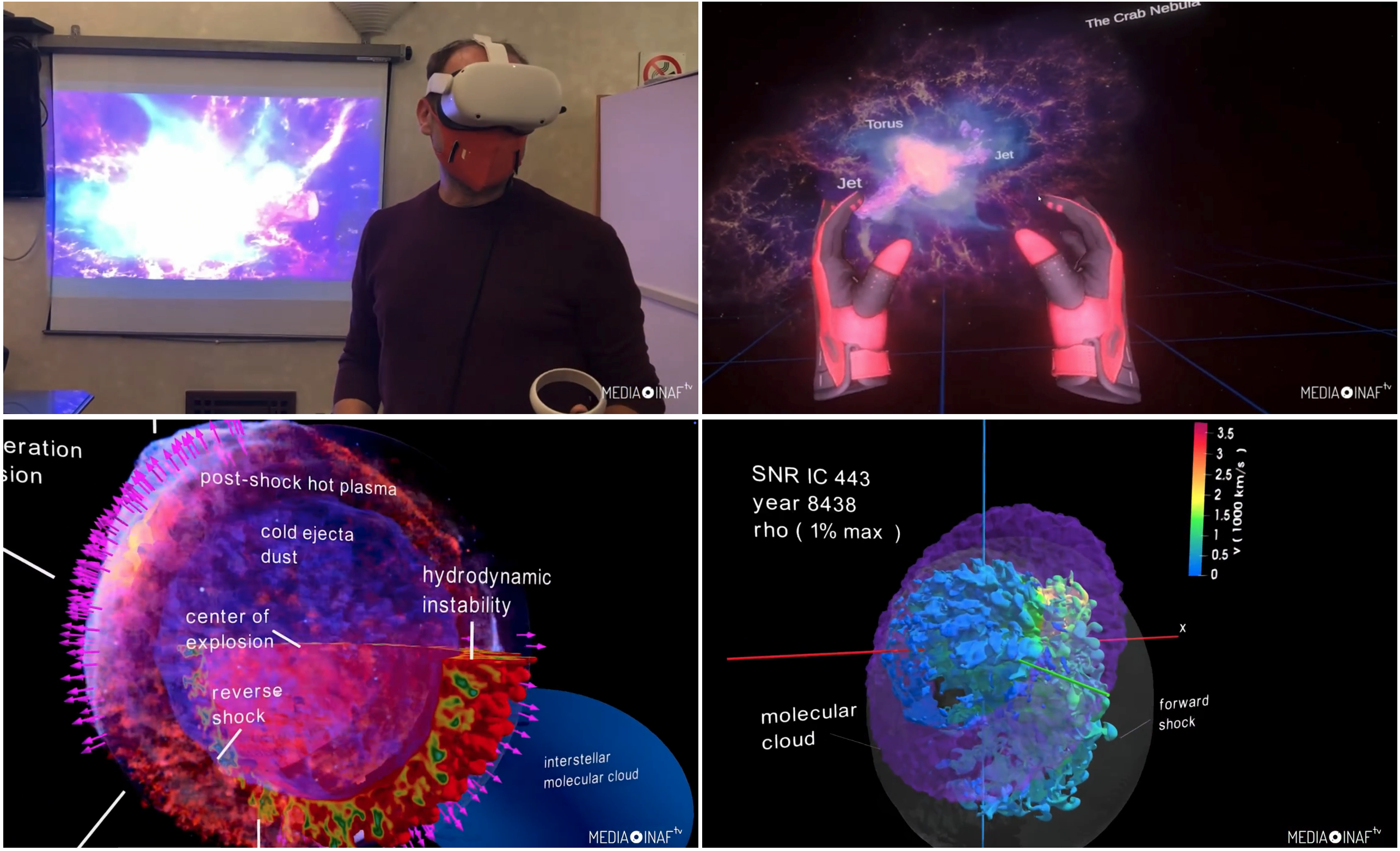}
\end{center}
\caption{Four views from StarBlast (\citealt{Miceli2022StarBlast}): a user interacting with the models (upper left); the Crab Nebula (upper right; \citealt{oda16}); a conceptual sketch illustrating the structural components of a supernova remnant (lower left); and supernova remnant IC 443 (lower right; \citealt{uog21}). Users interact with the 3D models through natural hand movements, while annotations identify key structural features, such as the torus and jet. Credit: Media-INAF. The models shown in the figure can also be explored interactively in a web browser via the following links: \url{https://skfb.ly/o7xVH}, \url{https://skfb.ly/6T7Iu}, \url{https://skfb.ly/6W9oM}.}\label{fig6}
\end{figure}

The second step was StarBlast, a standalone VR application developed with the support of the COST Action PHAROS (\citealt{Miceli2022StarBlast}). It places the user inside simulations and observations of supernova remnants and pulsar wind nebulae, with a voice-over in three languages, natural hand-based interaction, and a deeper level of content for students and researchers, who can access the references of each model (Fig.~\ref{fig6}). The audio consists of a narrated voice-over (English, Italian, and Spanish) that guides the user through each object, while annotations in the scene name the main structures. StarBlast was developed with an HTC VIVE Pro VR headset and is used with successive generations of Meta (formerly Oculus) Quest headsets, on which it runs as a standalone application, without a connection to a computer; a description and a video of the application, recorded by mirroring the view of the headset on a computer screen, are available at the project web page (Table~\ref{tab:resources}). StarBlast shows that immersive exploration of research-grade models is possible for non-experts, but the content is pre-processed: the user can navigate the model, not analyse it.

\subsection{VR tools for data analysis: from proof of concept to dedicated platforms}
\label{sec:3.4}

Moving from exploration to analysis is more demanding: the user must be able to change what is displayed (variable, threshold, region), extract quantities, and see the result in real time, which requires the VR environment to handle the simulation data themselves and not only pre-computed meshes. Game engines are natural candidates for this task, as they provide rendering, input handling, and support for the major VR platforms. We selected Unreal Engine 5 for its graphical capabilities, C++ scripting, and licensing policy. Unity, the most widely used engine for VR applications in science, would have been an equally valid choice; our preference was driven by the support of Unreal Engine for volumetric materials and high-quality real-time rendering, and by the possibility of programming the interaction in C++. General-purpose scientific tools, such as ParaView, also provide modes for VR headsets, which are convenient for the direct inspection of a dataset but offer less freedom in the design of custom interactions and user interfaces. We tested two operations that we consider the first building blocks of a VR analysis tool (\citealt{2023MmSAI..94a..13O}).

\emph{Volumetric rendering.} Real-time volumetric rendering of a data cube in VR is a task that some scientific visualization packages started to perform only recently (e.g., iDaVIE, see below). We converted two $512^3$ arrays of an IC 443 model (ejecta and molecular cloud densities; \citealt{uog21}) into tiled 2D slices packed into the color channels of a single texture, which Unreal Engine uses to build a Volumetric Material. Sliders on a wrist-mounted panel adjust the emission intensity and the balance between the two components in real time, and the model can be grabbed, rotated, and scaled with hand gestures.

\emph{Coupling with external software.} Rebuilding an analysis suite inside a game engine would require an enormous effort. We therefore tested the coupling with ParaView: a button in the VR scene triggers a Python script that loads the simulation output, extracts an isodensity surface with a user-defined threshold, and returns the new 3D object to the scene. For a $256^3$ cube the delay is about 4~s (tests performed with a Meta Quest headset and a Linux laptop).

\begin{figure}[t!]
\begin{center}
\includegraphics[width=16cm]{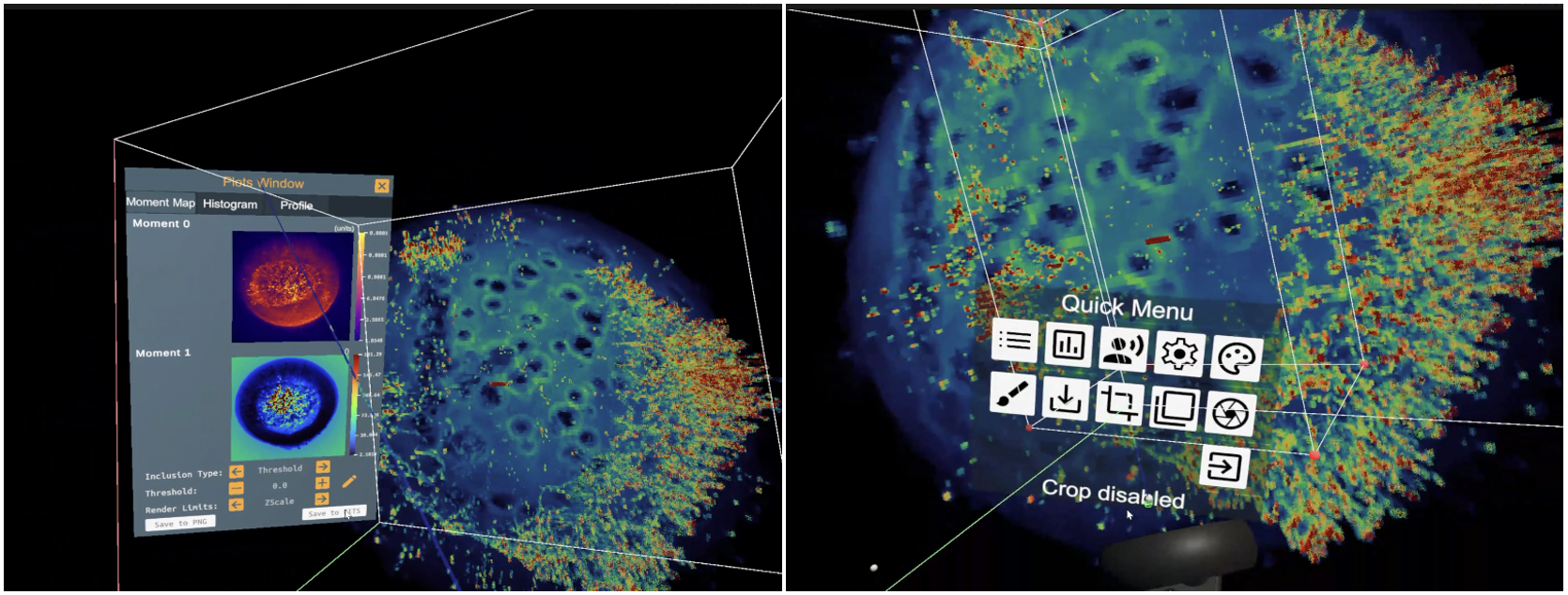}
\end{center}
\caption{Two stages of interactive analysis of a simulation using iDaVIE (\citealt{2021A&C....3700502J}), depicting the remnant of a neutrino-driven core-collapse supernova (\citealt{2025A&A...696A.108O, 2025A&A...696A.188O}). The left panel shows the selection of a color map and the display of quantitative information on the density distribution within the remnant. The right panel illustrates the use of the cropping tool to extract a subregion of the simulation for closer inspection. The model shown in the figure can also be explored interactively in a web browser via the following link: \url{https://skfb.ly/oGGyy}.}\label{fig7}
\end{figure}

These tests show that real-time volumetric rendering and VR-triggered analysis are feasible, but also reveal the cost of building a complete tool from scratch and the latency of an indirect coupling. We have not developed them further: the Unreal Engine project remained a prototype, which we abandoned in favor of the dedicated platform described below. A more sustainable route is offered by platforms designed from the start for interrogating 3D data in VR, such as iDaVIE\footnote{\url{https://idavie.readthedocs.io/en/v1.0.0/}}, an open-source suite developed at IDIA (South Africa) in collaboration with INAF-Osservatorio Astrofisico di Catania (\citealt{2021A&C....3700502J}), originally for large astronomical data cubes (see Fig.~\ref{fig7} for an application to a numerical simulation). The INAF-Catania group is now extending its use to numerical simulations. This is complementary to our approach: the 3DMAP-VR assets and StarBlast target dissemination and exploration, whereas iDaVIE targets the quantitative interrogation of the data.

\section{Interdisciplinary Nature of Astrophysical Imaging}
\label{sec4}

\subsection{Research}
\label{sec4.1}

The primary motivation for the work described in this paper is scientific. 3D simulations of supernova remnants, young stellar objects, or nova outbursts contain structures (filaments, shells, clumps, voids, magnetic topologies) whose shape and mutual arrangement carry physical information. Viewing them through a sequence of slices or a fixed 3D rendering makes it hard to appreciate that arrangement. The T Tauri model of Fig.~\ref{fig:2} illustrates this progression: the 2D slices (left panel) show the density at two cross sections, the static 3D rendering (right panel) shows the geometry of the funnels and of the field lines from a single viewpoint, and the interactive version of the same model\footnote{\url{https://skfb.ly/6RPnX}} allows the user to explore the configuration from any direction, either on a screen or in a headset. Immersive exploration contributes to research in at least three ways.

\begin{enumerate}

\item Identification of features. The ability to move freely around and inside a model helps to locate structures of interest and to judge their 3D relationships, for instance the interplay between ejecta knots and the surrounding shocked material in a remnant. This approach has contributed to the analysis of several models featured in our public galleries, revealing the formation of holes, filaments, and clumps in the ejecta, the development of filamentary networks, and the origin of specific structures, such as the ``Green Monster" in Cassiopeia A (e.g., \citealt{2025A&A...696A.108O, 2025A&A...696A.188O, 2025A&A...699A.305O}). In these cases the interactive 3D graphics are a distillation of the result: the same view that helped the researcher understand the model is then shared with the community.

\item Comparison with observations. Synthetic observables derived from simulations (e.g., X-ray emission) can be placed in the same space as the observational data, where (M)HD models and actual observations of supernovae, supernova remnants, and pulsar wind nebulae are shown side by side, with references provided for every object (e.g., \citealt{2024ApJ...977..118O, 2025A&A...699A.305O}) . This supports the Explore phase of our workflow, in which simulation results are connected with theoretical predictions and observations.

\item Quantitative interrogation. Beyond visual inspection, the platforms described in Sect.~\ref{sec:3.4} point towards tools in which the user can select regions, change thresholds, and extract quantities from within the immersive environment. This is the least mature aspect, and the point at which the experience of the INAF-Catania group with iDaVIE applied to numerical simulations will be most relevant.
\end{enumerate}

At this stage we do not claim that immersion yields discoveries that could not be obtained otherwise. What we can say is that it lowers the effort needed to see complex structures and to formulate hypotheses that are then tested with conventional quantitative analysis. Controlled user studies, still largely missing, would be needed to quantify the benefit. VR has also been applied to the scientific exploration of observational data cubes (\citealt{Baracaglia2020}), a survey of astronomers has assessed the role of advanced displays, including VR headsets (\citealt{2025A&C....5000896F}), and VR applications have been developed for supernova remnants (\citealt{Arcand2018, Ferrand2018}) and for large astrometric catalogs (\citealt{Sagrista2019}).

\subsection{Education}

The same assets are valuable in the classroom. Students often struggle with astrophysical objects because they are far larger than anything in everyday experience, are known only through projections, and are governed by the interplay of several physical processes. An immersive model addresses the first two difficulties directly, and a well-designed sketch representation (Sect.~\ref{sec2.3}) addresses the third.

In our experience, StarBlast adopts a layered approach that accommodates different levels of scientific knowledge and learning. A multilingual voice-over (English, Italian, and Spanish) provides an accessible introduction for non-experts, while a more in-depth level is designed for students, offering a clear representation of the system's structure and fostering an intuitive understanding of the underlying physical processes. StarBlast has been used to support lectures in the Astrophysics and Stellar Evolution courses at the University of Palermo.

We have not yet carried out a formal evaluation with the target audiences, and our evidence is therefore qualitative. At public events, StarBlast attracted queues of tens of people of all ages (from about 10 to 60 years) waiting to try the immersive experience, and the comments collected informally during the sessions were consistently positive, with frequent expressions of surprise and enjoyment from adults as well as children. The online models provide a complementary indicator of interest: as of November 2026, the Sketchfab collections have about 1\,400 followers, $6.66\times10^5$ views, $6.1\times10^3$ likes, and about $10^3$ downloads of the models available for download (that are only 10\% of those published). These numbers measure engagement, not learning or understanding. We plan a systematic evaluation, led by the co-author with expertise in educational technologies, to investigate how immersive visualizations support engagement, spatial understanding, and the communication of astrophysical concepts. The study will combine pre- and post-experience questionnaires, direct observation of the users, and semi-structured interviews, and will compare the immersive experience with desktop and printed material. This will allow us to assess the potential of VR as a tool for science communication and education on a quantitative basis.

The Sketchfab galleries also host a collection of schematic models illustrating the internal structure and anatomy of astrophysical objects, which serve as educational resources for student training. These models have been incorporated into a variety of educational and science communication initiatives worldwide, including the use of virtual reality for astronomy education in secondary schools in Malaysia; the Being Aarvam project promoted by the Payir Foundation in India; the Chandra X-ray Observatory Voyager digital museum of the Smithsonian Astrophysical Observatory\footnote{\url{https://3d.si.edu/collections/chandra}}; and activities at the Smithsonian National Museum of Natural History in Washington, D.C. These examples illustrate the versatility of interactive 3D models as educational resources across different contexts, from formal school education to museum-based learning and public engagement.

An unusual educational resource is the collection The Science of Science Fiction, in which the 3D models of scenes from well-known science-fiction films highlight which parts of them are scientifically accurate and which are not. Using popular culture as an entry point turns a familiar story into an occasion to discuss real physics, and to practise a critical reading of images.

\subsection{Public outreach and inclusion}

Public engagement is the area in which the project has achieved its broadest reach. The online galleries hosted on Sketchfab and ArtStation (Table~\ref{tab:resources}) are organized into thematic collections comprising, as of 2026, 112 models covering a wide range of subjects, including cosmic explosions, stars, planets, educational resources, and science fiction. The strong public response to models derived from numerical simulations encouraged us to expand the collection to include representations that are not directly simulation-based but instead illustrate astrophysical objects and phenomena in accordance with current scientific knowledge. This initiative led to the creation of ``The Art of Astrophysical Phenomena" collection.

\begin{table}[t!]
\caption{Online resources of the 3DMAP-VR project (statistics as of November 2026).}\label{tab:resources}
\centering
{\color{black}\small
\begin{tabular}{L{3.6cm}L{6.0cm}L{6.2cm}}
\hline
Resource & Content & Link \\
\hline
Sketchfab collections & 112 interactive 3D models (simulations, schematic models, artistic impressions, science fiction); about 1\,400 followers, $6.66\times10^5$ views & \url{https://sketchfab.com/sorlando/collections} \\
ArtStation gallery & renderings and models & \url{https://www.artstation.com/saorlando4} \\
StarBlast & VR tour of supernova remnants and pulsar wind nebulae; description and video & \url{https://www.unipa.it/dipartimenti/difc/Star-Blast-a-VR-tour-of-the-outcome-of-stellar-explosions/} \\
{\em SocialMente: condividiAMO l'universo} & video series (Italian) & \url{https://youtube.com/playlist?list=PLITL-h-D-WYQQ7UDMP3CNhp_eYMN94UPU} \\
{\em Universe in Hands} & video series (English) & \url{https://www.youtube.com/playlist?list=PLITL-h-D-WYRfehOoiTRx_bZ5YFI-bZ8w} \\
\hline
\end{tabular}}
\end{table}

The resulting 3D assets have been reused across a diverse range of science communication and outreach activities, including:

\begin{itemize}

\item Science communication videos. The models have been used in video series in Italian ({\em SocialMente: condividiAMO l’universo}) and English ({\em Universe in Hands}), presenting astrophysical objects and phenomena to broad audiences.

\item Public exhibitions and planetarium shows. The models have been featured in public engagement events and planetarium presentations, with several assets requested for use in these settings.

\item International scientific institutions. NASA has used some of the assets in a series of 3D visualizations of objects observed by X-ray observatories\footnote{\url{https://www.nasa.gov/universe/stellar-explosions-and-jets-showcased-in-new-three-dimensional-visualizations/}}, and makes some of them available as 3D-printable resources\footnote{\url{https://science.nasa.gov/3d-resources/}}, extending the reach of the project to audiences interested in high-energy astrophysics.

\item Virtual reality initiatives. Through the PHAROS network, within which StarBlast was developed, the models are freely accessible and compatible with the most widely used VR headsets, facilitating their integration into immersive educational and outreach experiences.

\item Planetarium documentaries. The California Academy of Sciences used one of our supernova remnant models to produce a documentary presented at the Morrison Planetarium in San Francisco in 2025 and 2026\footnote{Trailer: \url{https://www.youtube.com/watch?v=ECqxOYSKZZk}}.

\end{itemize}

In all these activities, the models are accompanied by context: a short description and the references of the underlying study on the online platforms, narration and annotations in StarBlast, and an explicit statement of whether a model is derived from a simulation, a schematic, or an artistic interpretation. These applications demonstrate how interactive 3D astrophysical models can transcend their original research context, becoming versatile resources for science communication across digital platforms, educational initiatives, museums, and immersive public experiences.

A particularly important application is accessibility. Visual media tend to exclude people with visual impairments, yet the 3D nature of our models makes them suitable for tactile representation: 3D-printed kits of some of our assets were produced for blind and low-vision audiences (\citealt{2019JCOM...18..201A, 2020FrEaS...8..541A, Ustamujic2026}). Here the interaction between simulation, digital 3D modeling, and fabrication opens a different sensory channel to astronomical objects, and shows that ``visualization" need not be limited to the visual. In the same spirit, the multilingual voice-over of StarBlast and the possibility of experiencing the models without any technical knowledge reduce language and expertise barriers.

For all these uses, the same caveat of Sect.~\ref{sec2.3} applies: the audience must know whether it is looking at simulation data, a schematic, or an artistic interpretation. Public trust in scientific imagery depends on this transparency.

\subsection{An interdisciplinary field}

\begin{figure}[t!]
\begin{center}
\includegraphics[width=17.5cm]{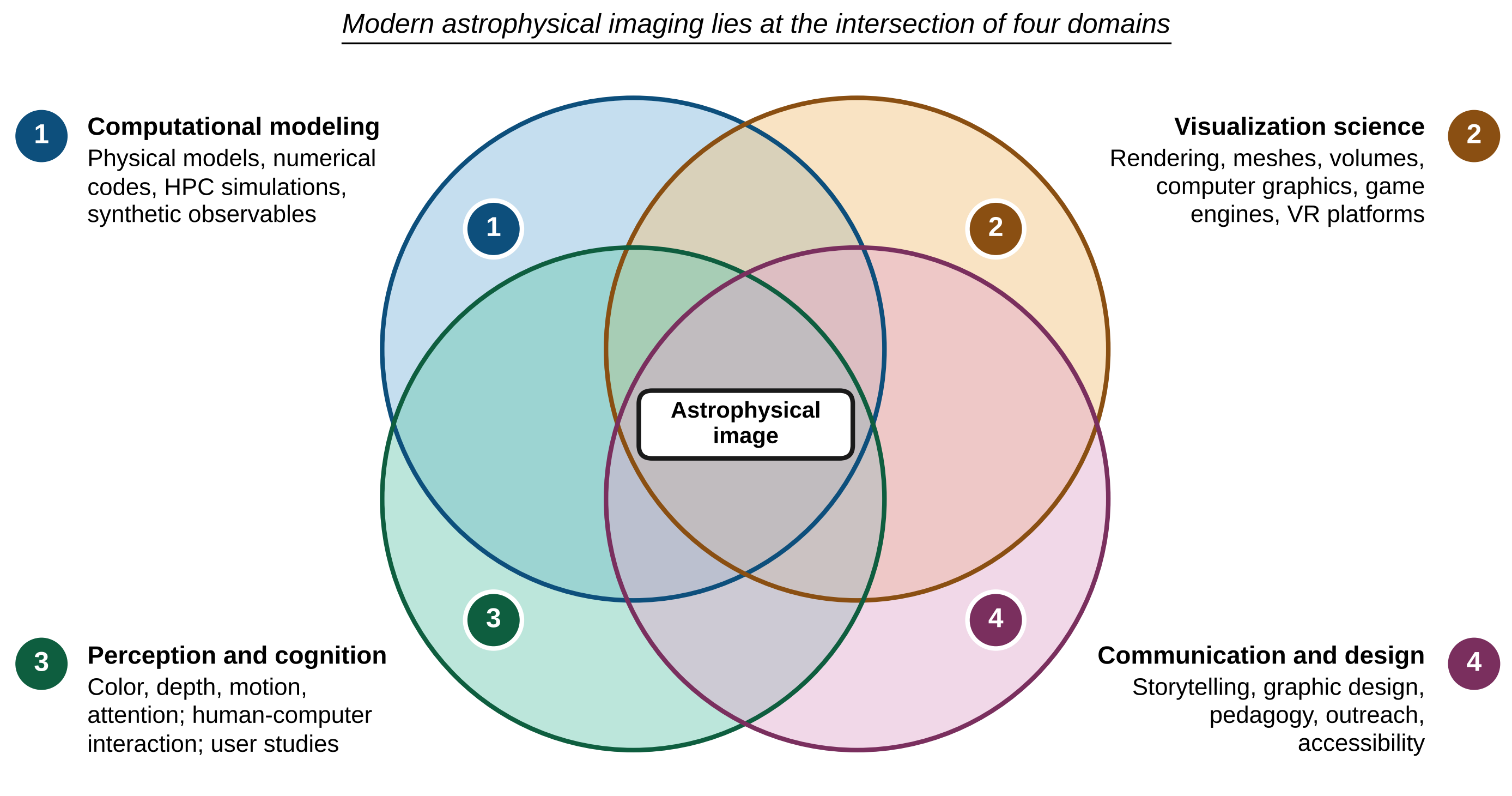}
\end{center}
\caption{Four domains converge in modern astrophysical imaging: (1) computational modeling, (2) visualization science and computer graphics, (3) perception and cognition, and (4) communication and design. The astrophysical image lies at their intersection.}\label{fig8}
\end{figure}

The activities above show that modern astrophysical imaging cannot be reduced to a technical problem. At least four domains converge in it (see Fig.~\ref{fig8}).

\begin{enumerate}

\item Computational modeling. The quality of the visualization is bounded by that of the simulation, and the way data are stored (which variables and snapshots are saved) determines what can be visualized later.

\item Visualization science and computer graphics. Rendering, mesh generation, and real-time engines developed for the games and film industries are now available to science, while scientific datasets (huge data cubes, non-standard geometries) pose challenges that stimulate new techniques.

\item Perception and cognition. Choices such as the color map (Fig.~\ref{fig:cmaps}), the use of depth cues (Fig.~\ref{fig5}), or the cognitive load of an interface are empirical questions (\citealt{Ware2012, Crameri2020}; on cognitive load, see \citealt{Padilla2018}); this is the domain in which astrophysical practice relies mostly on intuition, and where collaboration with experts would be most beneficial.

\item Communication, design, and education. Storytelling, graphic design, and pedagogy determine whether an image reaches and informs its audience; in our experience the best results come from teams that combine these skills with scientific expertise.

\end{enumerate}

This convergence also raises epistemological and ethical questions. Simulation images show a model, not a measurement, and immersive environments make the experience more convincing: a compelling visual can create a stronger impression of certainty than the underlying model justifies. Declaring the fidelity level (Sect.~\ref{sec2.3}), documenting the processing, and sharing tools and assets openly are therefore part of good practice.

In this sense, immersive visualization contributes to shaping new forms of astronomical knowledge, in which the boundary between analysis and communication becomes thinner, and the same representation can support discovery, learning, and public engagement. Making this possible requires training: the lecture on which part of this work is based, delivered in a school of computer graphics and AI, reflects the need for scientists, graphic specialists, and communicators to share a common language.

\section{Summary and Conclusions}
\label{sec5}

Numerical simulations of astrophysical phenomena now produce datasets whose complexity exceeds what can be grasped through slices and fixed projections alone. In this paper we have argued that visualization must be regarded as an integral part of the scientific workflow, a transformation process that supports exploration, interpretation, and analysis, in addition to its traditional communicative role. Immersive technologies strengthen this role by restoring the depth cues lost on a flat screen, allowing researchers to inspect intrinsically 3D structures directly rather than infer them from a sequence of views.

Drawing on the experience of the 3DMAP-VR project, we have described a progression from interactive 3D assets and standalone applications such as StarBlast, to proof-of-concept tools for volumetric rendering and VR-triggered analysis, and to dedicated platforms such as iDaVIE, which aim at quantitative interrogation of 3D data cubes, including numerical simulations. We have also shown that a single computational effort can feed several products, tailored through different levels of representation (scientific, schematic, artistic) to researchers, students, the general public, and audiences with visual impairments. The main open issues are performance with large datasets, quantitative rigour, controlled user studies of the benefits of immersion, collaborative environments, and interoperability among tools.

The most promising path forward is likely to involve interoperable tools that combine the strengths of conventional scientific-analysis software with the spatial exploration afforded by immersive environments. Progress will depend on scalable data handling, transparent and reproducible visualization pipelines, and systematic evaluation of which scientific and educational tasks benefit from immersion. Collaboration among astrophysicists, visualization specialists, perception researchers, and science communicators will be essential to turn these opportunities into robust and widely reusable methods.

\section*{Conflict of Interest Statement}
The authors declare that the research was conducted in the absence of any commercial or financial relationships that could be construed as a potential conflict of interest.

\section*{Author Contributions}
S. Orlando conceived and leads the 3DMAP-VR project (Principal Investigator), performed the numerical simulations and produced the model visualizations presented in this work, and wrote the manuscript. S. Ottaviano contributed to the conceptual framework related to learning, perception, and cognition in immersive environments, provided expertise on educational methodologies and critically revised the manuscript. All authors contributed to the article, approved the submitted version, and agree to be accountable for the content of the work.

\section*{Funding}
The development of the app StarBlast was supported by the COST Action PHAROS, thanks to the proposal ``Real power of virtual reality: developing a standalone app for outreach and teaching activities''.

\section*{Acknowledgments}
We acknowledge the high performance computing (HPC) facility at CINECA through the ISCRA programme and the SCAN (Sistema di Calcolo per l'Astrofisica Numerica) HPC facility at INAF-Osservatorio Astronomico di Palermo for the availability of HPC resources and support.

\section*{Data Availability Statement}
The models generated for this study can be found in the Sketchfab and Artstation platforms, links: \url{https://sketchfab.com/sorlando/collections}, \url{https://www.artstation.com/saorlando4}. A description and a video of StarBlast are available at \url{https://www.unipa.it/dipartimenti/difc/Star-Blast-a-VR-tour-of-the-outcome-of-stellar-explosions/}. The video series that use the models are available at \url{https://youtube.com/playlist?list=PLITL-h-D-WYQQ7UDMP3CNhp_eYMN94UPU} (Italian) and \url{https://www.youtube.com/playlist?list=PLITL-h-D-WYRfehOoiTRx_bZ5YFI-bZ8w} (English). The Unreal Engine 5 project described in Sect.~\ref{sec:3.4} was an exploratory prototype that is no longer maintained, and it is not publicly released.

\bibliographystyle{Frontiers-Harvard} 
\bibliography{references}

@string{aj="AJ"}

@string{apj="ApJ"}

@string{apjs="ApJS"}

@string{mnras="MNRAS"}

@string{pasa="Proc. Astron. Soc. Aust."}

@ARTICLE{for00,
   author = {{Fryxell}, B. and {Olson}, K. and {Ricker}, P. and {Timmes}, F.~X. and 
	{Zingale}, M. and {Lamb}, D.~Q. and {MacNeice}, P. and {Rosner}, R. and 
	{Truran}, J.~W. and {Tufo}, H.},
    title = "{FLASH: An Adaptive Mesh Hydrodynamics Code for Modeling Astrophysical Thermonuclear Flashes}",
  journal = {\apjs},
     year = 2000,
    month = nov,
   volume = 131,
    pages = {273-334},
      doi = {10.1086/317361},
   adsurl = {http://adsabs.harvard.edu/cgi-bin/nph-bib_query?bibcode=2000ApJS..131..273F&db_key=AST}
}

@ARTICLE{oda16,
       author = {{Olmi}, B. and {Del Zanna}, L. and {Amato}, E. and {Bucciantini}, N. and {Mignone}, A.},
        title = "{Multi-D magnetohydrodynamic modelling of pulsar wind nebulae: recent progress and open questions}",
      journal = {Journal of Plasma Physics},
         year = 2016,
        month = dec,
       volume = {82},
       number = {6},
          eid = {635820601},
        pages = {635820601},
          doi = {10.1017/S0022377816000957},
archivePrefix = {arXiv},
       eprint = {1610.07956},
 primaryClass = {astro-ph.HE},
       adsurl = {https://ui.adsabs.harvard.edu/abs/2016JPlPh..82f6301O}
}

@ARTICLE{uog21,
       author = {{Ustamujic}, S. and {Orlando}, S. and {Greco}, E. and {Miceli}, M. and {Bocchino}, F. and {Tutone}, A. and {Peres}, G.},
        title = "{Modeling the mixed-morphology supernova remnant IC 443. Origins of its complex morphology and X-ray emission}",
      journal = {\aap},
         year = 2021,
        month = may,
       volume = {649},
          eid = {A14},
        pages = {A14},
          doi = {10.1051/0004-6361/202039940},
archivePrefix = {arXiv},
       eprint = {2012.08017},
 primaryClass = {astro-ph.HE},
       adsurl = {https://ui.adsabs.harvard.edu/abs/2021A&A...649A..14U}
}

@ARTICLE{2019RNAAS...3..176O,
       author = {{Orlando}, Salvatore and {Pillitteri}, Ignazio and {Bocchino}, Fabrizio and {Daricello}, Laura and {Leonardi}, Laura},
        title = "{3DMAP-VR, A Project to Visualize Three-dimensional Models of Astrophysical Phenomena in Virtual Reality}",
      journal = {Research Notes of the American Astronomical Society},
         year = 2019,
        month = nov,
       volume = {3},
       number = {11},
          eid = {176},
        pages = {176},
          doi = {10.3847/2515-5172/ab5966},
archivePrefix = {arXiv},
       eprint = {1912.02649},
 primaryClass = {astro-ph.IM},
       adsurl = {https://ui.adsabs.harvard.edu/abs/2019RNAAS...3..176O}
}

@Online{Paraview,
author = {Kitware, Inc.},
title  = {ParaView – Open-source, multi-platform data analysis and visualization application},
year = 2022,
url    = {www.paraview.org},
}

@ARTICLE{2012ApJS..198....7M,
       author = {{Mignone}, A. and {Zanni}, C. and {Tzeferacos}, P. and {van Straalen}, B. and {Colella}, P. and {Bodo}, G.},
        title = "{The PLUTO Code for Adaptive Mesh Computations in Astrophysical Fluid Dynamics}",
      journal = {\apjs},
         year = 2012,
        month = jan,
       volume = {198},
       number = {1},
          eid = {7},
        pages = {7},
          doi = {10.1088/0067-0049/198/1/7},
archivePrefix = {arXiv},
       eprint = {1110.0740},
 primaryClass = {astro-ph.HE},
       adsurl = {https://ui.adsabs.harvard.edu/abs/2012ApJS..198....7M}
}

@ARTICLE{2011MNRAS.415.3380O,
       author = {{Orlando}, Salvatore and {Reale}, Fabio and {Peres}, Giovanni and {Mignone}, Andrea},
        title = "{Mass accretion to young stars triggered by flaring activity in circumstellar discs}",
      journal = {\mnras},
         year = 2011,
        month = aug,
       volume = {415},
       number = {4},
        pages = {3380-3392},
          doi = {10.1111/j.1365-2966.2011.18954.x},
archivePrefix = {arXiv},
       eprint = {1104.5107},
 primaryClass = {astro-ph.SR},
       adsurl = {https://ui.adsabs.harvard.edu/abs/2011MNRAS.415.3380O}
}

@ARTICLE{2019A&A...624A..50C,
       author = {{Colombo}, S. and {Orlando}, S. and {Peres}, G. and {Reale}, F. and {Argiroffi}, C. and {Bonito}, R. and {Ibgui}, L. and {Stehl{\'e}}, C.},
        title = "{New view of the corona of classical T Tauri stars: Effects of flaring activity in circumstellar disks}",
      journal = {\aap},
         year = 2019,
        month = apr,
       volume = {624},
          eid = {A50},
        pages = {A50},
          doi = {10.1051/0004-6361/201834342},
archivePrefix = {arXiv},
       eprint = {1902.07048},
 primaryClass = {astro-ph.SR},
       adsurl = {https://ui.adsabs.harvard.edu/abs/2019A&A...624A..50C}
}

@ARTICLE{2016A&A...596A..99U,
       author = {{Ustamujic}, S. and {Orlando}, S. and {Bonito}, R. and {Miceli}, M. and {G{\'o}mez de Castro}, A.~I. and {L{\'o}pez-Santiago}, J.},
        title = "{Formation of X-ray emitting stationary shocks in magnetized protostellar jets}",
      journal = {\aap},
         year = 2016,
        month = dec,
       volume = {596},
          eid = {A99},
        pages = {A99},
          doi = {10.1051/0004-6361/201628712},
archivePrefix = {arXiv},
       eprint = {1607.08172},
 primaryClass = {astro-ph.SR},
       adsurl = {https://ui.adsabs.harvard.edu/abs/2016A&A...596A..99U}
}

@ARTICLE{2023MmSAI..94a..13O,
       author = {{Orlando}, S. and {Miceli}, M. and {Lo Cicero}, U. and {Ustamujic}, S.},
        title = "{Virtual reality for the analysis and visualization of scientific numerical models}",
    journal = {Memorie della Societa Astronomica Italiana},
         year = 2023,
       volume = {94},
        month = jan,
        pages = {13},
          doi = {10.36116/MEMSAIT_94n1.2023.13},
archivePrefix = {arXiv},
       eprint = {2301.11334},
 primaryClass = {cs.HC},
       adsurl = {https://ui.adsabs.harvard.edu/abs/2023MmSAI..94a..13O}
}

@ARTICLE{2025A&A...696A.108O,
       author = {{Orlando}, S. and {Janka}, H.-T. and {Wongwathanarat}, A. and {Dickinson}, D. and {Milisavljevic}, D. and {Miceli}, M. and {Bocchino}, F. and {Temim}, T. and {De Looze}, I. and {Patnaude}, D.},
        title = "{Filamentary ejecta network in Cassiopeia A reveals fingerprints of the supernova explosion mechanism}",
      journal = {\aap},
         year = 2025,
        month = apr,
       volume = {696},
          eid = {A108},
        pages = {A108},
          doi = {10.1051/0004-6361/202553833},
archivePrefix = {arXiv},
       eprint = {2503.00130},
 primaryClass = {astro-ph.HE},
       adsurl = {https://ui.adsabs.harvard.edu/abs/2025A&A...696A.108O}
}

@ARTICLE{2017MNRAS.464.5003O,
       author = {{Orlando}, Salvatore and {Drake}, Jeremy J. and {Miceli}, Marco},
        title = "{Origin of asymmetries in X-ray emission lines from the blast wave of the 2014 outburst of nova V745 Sco}",
      journal = {\mnras},
         year = 2017,
        month = feb,
       volume = {464},
       number = {4},
        pages = {5003-5017},
          doi = {10.1093/mnras/stw2718},
archivePrefix = {arXiv},
       eprint = {1610.05692},
 primaryClass = {astro-ph.HE},
       adsurl = {https://ui.adsabs.harvard.edu/abs/2017MNRAS.464.5003O}
}

@ARTICLE{2026A&C....5501068T,
       author = {{Tudisco}, Giuseppe and {Vitello}, Fabio and {Becciani}, Ugo and {Sciacca}, Eva and {Montalto}, Bruno and {Olmi}, Simone and {Carello}, Fernando and {Farci}, Matteo and {Di Francesco}, Marco},
        title = "{Enabling scalable astrophysical visualization through HPC: The VisIVO experience}",
      journal = {Astronomy and Computing},
         year = 2026,
        month = apr,
       volume = {55},
          eid = {101068},
        pages = {101068},
          doi = {10.1016/j.ascom.2026.101068},
       adsurl = {https://ui.adsabs.harvard.edu/abs/2026A&C....5501068T}
}

@incollection{Dwyer2018,
  author    = {Dwyer, Tim and Marriott, Kim and Isenberg, Tobias and Klein, Karsten and Riche, Nathalie and Schreiber, Falk and Stuerzlinger, Wolfgang and Thomas, Bruce H.},
  title     = {Immersive Analytics: An Introduction},
  booktitle = {Immersive Analytics},
  series    = {Lecture Notes in Computer Science},
  volume    = {11190},
  publisher = {Springer},
  address   = {Cham},
  pages     = {1--23},
  year      = {2018},
  doi       = {10.1007/978-3-030-01388-2_1}
}

@article{Bowman2007,
  author  = {Bowman, Doug A. and McMahan, Ryan P.},
  title   = {Virtual Reality: How Much Immersion Is Enough?},
  journal = {Computer},
  volume  = {40},
  number  = {7},
  pages   = {36--43},
  year    = {2007},
  publisher = {IEEE},
  doi     = {10.1109/MC.2007.257}
}

@book{Munzner2014,
  author    = {Munzner, Tamara},
  title     = {Visualization Analysis and Design},
  series    = {A K Peters Visualization Series},
  publisher = {CRC Press},
  address   = {Boca Raton, FL},
  year      = {2014},
  doi       = {10.1201/b17511}
}

@ARTICLE{2025A&C....5000896F,
       author = {{Fluke}, C.~J. and {Walsh}, H.~K. and {de Zoete Grundy}, L. and {Brady}, B.},
        title = "{Virtual realities: Is there only one advanced image display that astronomers need?}",
      journal = {Astronomy and Computing},
         year = 2025,
        month = jan,
       volume = {50},
          eid = {100896},
        pages = {100896},
          doi = {10.1016/j.ascom.2024.100896},
archivePrefix = {arXiv},
       eprint = {2412.12383},
 primaryClass = {astro-ph.IM},
       adsurl = {https://ui.adsabs.harvard.edu/abs/2025A&C....5000896F}
}

@ARTICLE{2025A&A...696A.188O,
       author = {{Orlando}, S. and {Janka}, H.-T. and {Wongwathanarat}, A. and {Bocchino}, F. and {De Looze}, I. and {Milisavljevic}, D. and {Miceli}, M. and {Temim}, T. and {Rho}, J. and {Nagataki}, S. and {Ono}, M. and {Sapienza}, V. and {Greco}, E.},
        title = "{Origin of holes and rings in the Green Monster of Cassiopeia A: Insights from 3D magnetohydrodynamic simulations}",
      journal = {\aap},
         year = 2025,
        month = apr,
       volume = {696},
          eid = {A188},
        pages = {A188},
          doi = {10.1051/0004-6361/202553902},
archivePrefix = {arXiv},
       eprint = {2503.14455},
 primaryClass = {astro-ph.HE},
       adsurl = {https://ui.adsabs.harvard.edu/abs/2025A&A...696A.188O}
}

@misc{Miceli2022StarBlast,
  author       = {Miceli, Marco and
                  Orlando, Salvatore and
                  Bocchino, Fabrizio and
                  Leonardi, Laura and
                  Daricello, Laura and
                  Olmi, Barbara and
                  Ustamujic, Sabina and
                  Greco, Emanuele and
                  Pillitteri, Ignazio},
  title        = {{StarBlast: a VR tour of the outcome of stellar explosions}},
  year         = {2022},
  publisher    = {{INAF -- OA Palermo}},
  doi          = {10.20371/INAF/DS/2022_ds_00001},
  url          = {https://doi.org/10.20371/INAF/DS/2022_ds_00001}
}

@ARTICLE{Rector2007,
       author = {{Rector}, Travis A. and {Levay}, Zoltan G. and {Frattare}, Lisa M. and {English}, Jayanne and {Pu'uohau-Pummill}, Kirk},
        title = "{Image-Processing Techniques for the Creation of Presentation-Quality Astronomical Images}",
      journal = {\aj},
         year = 2007,
        month = feb,
       volume = {133},
       number = {2},
        pages = {598-611},
          doi = {10.1086/510117},
archivePrefix = {arXiv},
       eprint = {astro-ph/0412138},
 primaryClass = {astro-ph},
       adsurl = {https://ui.adsabs.harvard.edu/abs/2007AJ....133..598R}
}

@article{Arcand2013,
  author  = {Arcand, Kimberly K. and Watzke, Megan and Rector, Travis and Levay, Zoltan G. and DePasquale, Joseph and Smarr, Olivia},
  title   = {Processing Color in Astronomical Imagery},
  journal = {Studies in Media and Communication},
  volume  = {1},
  number  = {2},
  pages   = {25--34},
  year    = {2013},
  doi     = {10.11114/smc.v1i2.198}
}

@book{Ware2012,
  author    = {Ware, Colin},
  title     = {Information Visualization: Perception for Design},
  edition   = {3},
  publisher = {Morgan Kaufmann},
  address   = {Waltham, MA},
  year      = {2012},
  isbn      = {978-0-12-381464-7}
}

@article{Padilla2018,
  author  = {Padilla, Lace M. and Creem-Regehr, Sarah H. and Hegarty, Mary and Stefanucci, Jeanine K.},
  title   = {Decision making with visualizations: a cognitive framework across disciplines},
  journal = {Cognitive Research: Principles and Implications},
  volume  = {3},
  pages   = {29},
  year    = {2018},
  doi     = {10.1186/s41235-018-0120-9}
}

@ARTICLE{2024ApJ...977..118O,
       author = {{Orlando}, Salvatore and {Greco}, Emanuele and {Hirai}, Ryosuke and {Matsuoka}, Tomoki and {Miceli}, Marco and {Nagataki}, Shigheiro and {Ono}, Masaomi and {Chen}, Ke-Jung and {Milisavljevic}, Dan and {Patnaude}, Daniel and {Bocchino}, Fabrizio and {Elias-Rosa}, Nancy},
        title = "{Constraining the Circumstellar Medium Structure and Progenitor Mass-loss History of Interacting Supernovae Through 3D Hydrodynamic Modeling: The Case of SN 2014C}",
      journal = {\apj},
         year = 2024,
        month = dec,
       volume = {977},
       number = {1},
          eid = {118},
        pages = {118},
          doi = {10.3847/1538-4357/ad8ac8},
archivePrefix = {arXiv},
       eprint = {2410.17699},
 primaryClass = {astro-ph.HE},
       adsurl = {https://ui.adsabs.harvard.edu/abs/2024ApJ...977..118O}
}

@ARTICLE{2025A&A...699A.305O,
       author = {{Orlando}, S. and {Miceli}, M. and {Ono}, M. and {Nagataki}, S. and {Aloy}, M.-A. and {Bocchino}, F. and {Gabler}, M. and {Giudici}, B. and {Giuffrida}, R. and {Greco}, E. and {La Malfa}, G. and {Lee}, S.-H. and {Obergaulinger}, M. and {Petruk}, O. and {Sapienza}, V. and {Ustamujic}, S. and {Weng}, J.},
        title = "{Tracing the ejecta structure of supernova 1987A: Insights and diagnostics from 3D magnetohydrodynamic simulations}",
      journal = {\aap},
         year = 2025,
        month = jul,
       volume = {699},
          eid = {A305},
        pages = {A305},
          doi = {10.1051/0004-6361/202554862},
archivePrefix = {arXiv},
       eprint = {2504.19896},
 primaryClass = {astro-ph.HE},
       adsurl = {https://ui.adsabs.harvard.edu/abs/2025A&A...699A.305O}
}

@ARTICLE{2021A&C....3700502J,
       author = {{Jarrett}, T.~H. and {Comrie}, A. and {Marchetti}, L. and {Sivitilli}, A. and {Macfarlane}, S. and {Vitello}, F. and {Becciani}, U. and {Taylor}, A.~R. and {van der Hulst}, J.~M. and {Serra}, P. and {Katz}, N. and {Cluver}, M.~E.},
        title = "{Exploring and interrogating astrophysical data in virtual reality}",
      journal = {Astronomy and Computing},
         year = 2021,
        month = oct,
       volume = {37},
          eid = {100502},
        pages = {100502},
          doi = {10.1016/j.ascom.2021.100502},
archivePrefix = {arXiv},
       eprint = {2012.10342},
 primaryClass = {astro-ph.IM},
       adsurl = {https://ui.adsabs.harvard.edu/abs/2021A&C....3700502J}
}

@ARTICLE{2025A&A...704A.144O,
       author = {{Orlando}, S. and {Chomiuk}, L. and {Drake}, J.~J. and {Miceli}, M. and {Bocchino}, F. and {Petruk}, O.},
        title = "{Predicting the X-ray signatures of the imminent T Coronae Borealis outburst through 3D hydrodynamic modeling}",
      journal = {\aap},
         year = 2025,
        month = dec,
       volume = {704},
          eid = {A144},
        pages = {A144},
          doi = {10.1051/0004-6361/202556617},
archivePrefix = {arXiv},
       eprint = {2507.20334},
 primaryClass = {astro-ph.HE},
       adsurl = {https://ui.adsabs.harvard.edu/abs/2025A&A...704A.144O}
}

@unpublished{Ustamujic2026,
  author = {Ustamujic, Sabina and Bonito, Rosaria and Venuti, Laura and Lo Cicero, Ugo and Orlando, Salvatore},
  title  = {Accretion/ejection processes in young stellar objects: {3D} models for a more inclusive science},
  year   = {2026},
  note   = {Frontiers, in press}
}

@ARTICLE{2013MNRAS.429.2442H,
       author = {{Hassan}, A.~H. and {Fluke}, C.~J. and {Barnes}, D.~G. and {Kilborn}, V.~A.},
        title = "{Tera-scale astronomical data analysis and visualization}",
      journal = {\mnras},
         year = 2013,
        month = mar,
       volume = {429},
       number = {3},
        pages = {2442-2455},
          doi = {10.1093/mnras/sts513},
archivePrefix = {arXiv},
       eprint = {1211.4896},
 primaryClass = {astro-ph.IM},
       adsurl = {https://ui.adsabs.harvard.edu/abs/2013MNRAS.429.2442H}
}

@ARTICLE{2011PASA...28..150H,
       author = {{Hassan}, Amr and {Fluke}, Christopher J.},
        title = "{Scientific Visualization in Astronomy: Towards the Petascale Astronomy Era}",
      journal = {\pasa},
         year = 2011,
        month = jun,
       volume = {28},
       number = {2},
        pages = {150-170},
          doi = {10.1071/AS10031},
archivePrefix = {arXiv},
       eprint = {1102.5123},
 primaryClass = {astro-ph.IM},
       adsurl = {https://ui.adsabs.harvard.edu/abs/2011PASA...28..150H}
}

@ARTICLE{2008NJPh...10l5008K,
       author = {{Kapferer}, W. and {Riser}, T.},
        title = "{Visualization needs and techniques for astrophysical simulations}",
      journal = {New Journal of Physics},
         year = 2008,
        month = dec,
       volume = {10},
       number = {12},
          eid = {125008},
        pages = {125008},
          doi = {10.1088/1367-2630/10/12/125008},
       adsurl = {https://ui.adsabs.harvard.edu/abs/2008NJPh...10l5008K}
}

@ARTICLE{2019JCOM...18..201A,
       author = {{Arcand}, Kimberly and {Jubett}, April and {Watzke}, Megan and {Price}, Sara and {Williamson}, Kelly and {Edmonds}, Peter},
        title = "{Touching the stars: improving NASA 3D printed data sets with blind and visually impaired audiences}",
      journal = {JCOM Journal of Science Communication},
         year = 2019,
        month = jul,
       volume = {18},
          eid = {18040201},
        pages = {18040201},
          doi = {10.22323/2.18040201},
       adsurl = {https://ui.adsabs.harvard.edu/abs/2019JCOM...18..201A}
}

@ARTICLE{2020FrEaS...8..541A,
       author = {{Arcand}, Kimberly K. and {Price}, Sara R. and {Watzke}, Megan},
        title = "{Holding the Cosmos in Your Hand: Developing 3D Modeling and Printing Pipelines for Communications and Research}",
      journal = {Frontiers in Earth Science},
         year = 2020,
        month = nov,
       volume = {8},
          eid = {590295},
        pages = {590295},
          doi = {10.3389/feart.2020.590295},
archivePrefix = {arXiv},
       eprint = {2012.02789},
 primaryClass = {astro-ph.IM},
       adsurl = {https://ui.adsabs.harvard.edu/abs/2020FrEaS...8..541A}
}

@book{Tufte2001,
  author    = {Tufte, Edward R.},
  title     = {The Visual Display of Quantitative Information},
  edition   = {2},
  publisher = {Graphics Press},
  address   = {Cheshire, CT},
  year      = {2001}
}

@book{Marriott2018,
  editor    = {Marriott, Kim and Schreiber, Falk and Dwyer, Tim and Klein, Karsten and Henry Riche, Nathalie and Itoh, Takayuki and Stuerzlinger, Wolfgang and Thomas, Bruce H.},
  title     = {Immersive Analytics},
  series    = {Lecture Notes in Computer Science},
  volume    = {11190},
  publisher = {Springer},
  address   = {Cham},
  year      = {2018},
  doi       = {10.1007/978-3-030-01388-2}
}

@article{Crameri2020,
  author  = {Crameri, Fabio and Shephard, Grace E. and Heron, Philip J.},
  title   = {The misuse of colour in science communication},
  journal = {Nature Communications},
  volume  = {11},
  pages   = {5444},
  year    = {2020},
  doi     = {10.1038/s41467-020-19160-7}
}

@article{Borland2007,
  author  = {Borland, David and Taylor II, Russell M.},
  title   = {Rainbow Color Map (Still) Considered Harmful},
  journal = {IEEE Computer Graphics and Applications},
  volume  = {27},
  number  = {2},
  pages   = {14--17},
  year    = {2007},
  doi     = {10.1109/MCG.2007.323435}
}

@article{Nunez2018,
  author  = {Nu{\~n}ez, Jamie R. and Anderton, Christopher R. and Renslow, Ryan S.},
  title   = {Optimizing colormaps with consideration for color vision deficiency to enable accurate interpretation of scientific data},
  journal = {PLOS ONE},
  volume  = {13},
  number  = {7},
  pages   = {e0199239},
  year    = {2018},
  doi     = {10.1371/journal.pone.0199239}
}

@article{Borner2019,
  author  = {B{\"o}rner, Katy and Bueckle, Andreas and Ginda, Michael},
  title   = {Data visualization literacy: Definitions, conceptual frameworks, exercises, and assessments},
  journal = {Proceedings of the National Academy of Sciences},
  volume  = {116},
  number  = {6},
  pages   = {1857--1864},
  year    = {2019},
  doi     = {10.1073/pnas.1807180116}
}

@article{Ferrand2018,
  author  = {Ferrand, Gilles and Warren, Don},
  title   = {Engaging the Public with Supernova and Supernova Remnant Research Using Virtual Reality},
  journal = {Communicating Astronomy with the Public Journal},
  number  = {24},
  pages   = {25--31},
  year    = {2018}
}

@article{Arcand2018,
  author  = {Arcand, Kimberly K. and Jiang, Elaine and Price, Sara and Watzke, Megan and Sgouros, Tom and Edmonds, Peter},
  title   = {Walking Through an Exploded Star: Rendering Supernova Remnant {Cassiopeia A} into Virtual Reality},
  journal = {Communicating Astronomy with the Public Journal},
  number  = {24},
  pages   = {17--24},
  year    = {2018}
}

@article{Baracaglia2020,
  author  = {Baracaglia, Enrico and Vogt, Fr{\'e}d{\'e}ric P. A.},
  title   = {{E0102-VR}: Exploring the scientific potential of Virtual Reality for observational astrophysics},
  journal = {Astronomy and Computing},
  volume  = {30},
  pages   = {100352},
  year    = {2020},
  doi     = {10.1016/j.ascom.2019.100352}
}

@article{Sagrista2019,
  author  = {Sagrist{\`a}, Antoni and Jordan, Stefan and M{\"u}ller, Thomas and Sadlo, Filip},
  title   = {{Gaia Sky}: Navigating the {Gaia} Catalog},
  journal = {IEEE Transactions on Visualization and Computer Graphics},
  volume  = {25},
  number  = {1},
  pages   = {1070--1079},
  year    = {2019},
  doi     = {10.1109/TVCG.2018.2864508}
}

@inproceedings{CruzNeira1993,
  author    = {Cruz-Neira, Carolina and Sandin, Daniel J. and DeFanti, Thomas A.},
  title     = {Surround-screen projection-based virtual reality: the design and implementation of the {CAVE}},
  booktitle = {Proceedings of the 20th Annual Conference on Computer Graphics and Interactive Techniques (SIGGRAPH '93)},
  pages     = {135--142},
  publisher = {ACM},
  address   = {New York, NY, USA},
  year      = {1993},
  doi       = {10.1145/166117.166134}
}

@article{LaViola2000,
  author  = {LaViola Jr., Joseph J.},
  title   = {A discussion of cybersickness in virtual environments},
  journal = {ACM SIGCHI Bulletin},
  volume  = {32},
  number  = {1},
  pages   = {47--56},
  year    = {2000},
  doi     = {10.1145/333329.333344}
}

@article{Colgate1966,
  author  = {Colgate, Stirling A. and White, Richard H.},
  title   = {The Hydrodynamic Behavior of Supernovae Explosions},
  journal = {The Astrophysical Journal},
  volume  = {143},
  pages   = {626},
  year    = {1966},
  doi     = {10.1086/148549}
}

\end{document}